\documentclass[]{fairmeta}

\newif\ifnotes
\notesfalse
\ifnotes
\fi
\usepackage[T1]{fontenc}
\usepackage{amsmath,amssymb}
\usepackage{booktabs}
\usepackage{newunicodechar}
\newunicodechar{¬}{\ensuremath{\neg}}
\newunicodechar{σ}{\ensuremath{\sigma}}
\newunicodechar{∀}{\ensuremath{\forall}}
\newunicodechar{→}{\ensuremath{\to}}
\newunicodechar{∧}{\ensuremath{\wedge}}
\newunicodechar{∨}{\ensuremath{\vee}}
\newunicodechar{∃}{\ensuremath{\exists}}
\newunicodechar{↔}{\ensuremath{\leftrightarrow}}
\usepackage{textcomp}
\usepackage{listings}
\lstdefinelanguage{lean}{
  keywords={def,theorem,inductive,structure,abbrev,where,by,fun,match,with},
  sensitive=true,
  morecomment=[l]{--},
}
\lstdefinestyle{lean}{language=lean, basicstyle=\fontfamily{fvm}\selectfont\footnotesize,
  keywordstyle=\bfseries, commentstyle=\itshape,
  literate={{∀}{{$\forall$}}1 {→}{{$\to$}}1 {∃}{{$\exists$}}1 {↔}{{$\leftrightarrow$}}1 {∧}{{$\wedge$}}1 {∨}{{$\vee$}}1 {¬}{{$\neg$}}1
    {σ}{{$\sigma$}}1 {₀}{{$_0$}}1 {×}{{$\times$}}1},
  columns=fixed, keepspaces=true, upquote=true, aboveskip=0.6ex, belowskip=0.6ex}
\lstdefinelanguage{lhl}{
  morekeywords={globals,arrays,locals,main,if,then,else,while,do,skip,return,
    havoc,assert,assume,call,await,true,false},
  sensitive=true}
\lstdefinestyle{lhl}{language=lhl, basicstyle=\fontfamily{fvm}\selectfont\footnotesize,
  keywordstyle=\bfseries,
  literate={<=}{{$\le$}}1 {||}{{$\parallel$}}2 {⟨}{{$\langle$}}1 {⟩}{{$\rangle$}}1,
  columns=fixed, keepspaces=true, aboveskip=0.6ex, belowskip=0.6ex}
\usepackage{mathpartir}
\usepackage{pgfplots}
\pgfplotsset{compat=1.18}
\usepgfplotslibrary{groupplots}
\definecolor{cOpsem}{HTML}{7A7A7A}
\definecolor{cHoare}{HTML}{2A78D6}
\definecolor{cWp}{HTML}{1BAF7A}
\definecolor{cVcgen}{HTML}{EB6834}
\definecolor{cRG}{HTML}{8E44AD}
\usepackage{stmaryrd}
\usepackage{array}
\usepackage{xcolor}

\newcommand{\hsc}[1]{\texorpdfstring{\scalebox{0.82}[0.82]{\MakeUppercase{#1}}}{#1}}
\newcommand{\lean}[1]{\texttt{\detokenize{#1}}}
\newcommand{\LHL}{LHL}
\newcommand{\triple}[3]{\models \{#1\}\ #2\ \{#3\}}
\newcommand{\prog}{\mathsf{P}}
\newcommand{\cf}[1]{\lceil #1\rceil}

\newcommand{\cres}[3]{F \vdash \config{#1}{#2} \to #3}

\newcommand{\rg}[4]{\Gamma;\ \mathcal{R},\mathcal{G} \models \{#1\}\ #2\ \{#3 \mid #4\}}

\newcommand{\hj}[3]{\prog \vdash_\Gamma \{#1\}\ #2\ \{#3\}}
\newcommand{\onok}[2]{#1 \triangleright #2}
\newcommand{\WP}{\text{\textsc{wp}}}
\newcommand{\wj}[3]{#1 \in \WP_\Gamma\llbracket #2\rrbracket\,#3}

\newcommand{\config}[2]{\langle #1,\, #2\rangle}
\newcommand{\eval}[2]{\llbracket #1\rrbracket #2}
\newcommand{\bs}[3]{\prog \vdash \config{#1}{#2} \Downarrow #3}
\newcommand{\writearr}[4]{\mathsf{write}(#1, #2, #3, #4)}
\newcommand{\ok}{\mathsf{ok}}
\newcommand{\err}{\mathsf{error}}
\newcommand{\retn}{\mathsf{ret}}
\newcommand{\kw}[1]{\mathtt{#1}}
\ifnotes
  \usepackage{todonotes}
  \let\origtodo\todo
  \newcommand{\mnote}[3][gray]{%
    \origtodo[color=#1!30, size=\scriptsize]{\textbf{#2:} #3}}
\else
  \newcommand{\mnote}[3][gray]{}
\fi

\providecommand{\todo}[1]{}
\renewcommand{\todo}[1]{{\color{red}[TODO: #1]}}

\title{Leanified Hoare Logic}
\author{David Pichardie, Azalea Raad, Sacha-{\'E}lie Ayoun, Maya Bechler-Speicher, Akos Hajdu, Mark Harman,
Pascal Kesseli, Yong Lin,
Robert Rusch, Opale Sj{\"o}stedt, Martin Trojer, Zheng Zhao, Peter O'Hearn}

\affiliation{Meta Superintelligence Labs}

\abstract{
AI agents are increasingly able to reason about code, and in particular to find
logical proofs. Such proofs can establish that a program meets its specification
for every input, which is stronger than any amount of testing. We describe
Leanified Hoare Logic (LHL), a minimal embedding of the most fundamental theory of
code proof into the Lean proof assistant, where the kernel checks every proof
against the operational semantics of the language, and the agent is an untrusted
helper. We ask which deductive proof method makes the agent's job easiest, and
report initial experiments on four methods (operational semantics, Hoare logic,
weakest preconditions, verification-condition generation) over three benchmark
families. AI-assisted code proof is still in its early days: we share this research
so that the community can build on it and challenge it.
}
\date{Draft, \today}

\begin{document}

\maketitle

\section{Introduction}

In program proof, two traditions have lived side by side. The \emph{deductive}
approach (Boogie~\citep{boogie}, Why3~\citep{why3}) proves rich functional
properties, at the price of annotations (loop invariants, specifications of
internal functions) and of generated verification conditions that SMT
solvers~\citep{z3} do not always discharge. \emph{Static analysis}
(Infer~\citep{infer}, Astr\'ee~\citep{astree}) is fully automatic and highly
scalable, but is generally dedicated to less rich properties.

AI agents are becoming more capable of reasoning about code, and their ability to
find logical proofs is improving. Such proofs can establish that a formalized
specification holds for every input to a piece of code, which no amount of testing
can do. Our experience, reported here alongside other recent advances in the field,
suggests that proofs of program correctness are becoming more practically viable.
Deductive methods may then draw on the symbolic computation of static analyses,
with agents supplying invariants, lemmas and proof scripts where static analyses
or SMT solvers fail.

For an agent to search for proofs of the right things, we advocate revisiting
Appel's Foundational Proof-Carrying Code~\citep{fpcc}, as a single model of trust
for all these approaches. In FPCC, the code producer ships a proof, in a
foundational logic, that the machine code satisfies a safety predicate defined
directly from the semantics of the machine; the consumer trusts a small proof
checker and that semantics, and no verifier. We revisit it not to ship semantic
proofs, but to build semantic tools whose only trusted base is expressed in
terms of the operational semantics of the language, and not of hard-coded
reasoning rules or black-box solvers. To this end, we build new program-proof
tools directly inside a proof assistant such as Lean~\citep{lean4} or Rocq~\citep{rocq}. The
agent, the static analyses and the solvers are then untrusted helpers, and the
kernel of the proof assistant checks everything, under the assumption that the
formal semantics we use is trustworthy.

We define  an instantiation of the FPCC framework using perhaps the most fundamental of all verification theories,   \citet{Hoare69a}'s Logic, together with the Lean proof assistant. This Leanified Hoare Logic (LHL) uses a simple programming language reminiscent of Hoare's, with assignment and arrays but no heap or data abstraction or dynamic programming concepts.  There are good reasons to consider extensions, but we have purposely kept the starting point small in order to study initial questions in relative isolation.

By writing the semantics of a Hoare triple in Lean, we obtain a minimal setting which can already be used, in principle, to prove any program that has first
been translated into our language.
We have used the ideas of LHL internally at Meta to prove
theorems about real code foundational libraries on which the company depends, uncovering
serious bugs on the way.  Our concern in this report is more foundational: to define LHL for our theoretical programming language, and  to begin to use it as a laboratory to explore proof methods.
We consider the  question:
\emph{which deductive proof method makes the agent's work easiest?} Our
approach is experimental. We propose a notion of \emph{proof easiness}, made
of several sensors: whether the agent succeeds within a fixed budget of
\emph{Lean checker calls}, how many of them it needs, how many tokens it spends, and
how much work Lean spends on the proof it finds. We consider three families of
benchmarks and run the same agent on the same programs under different proof
methods. The model is Muse Wonder, developed by Meta Superintelligence Labs. The experiments on the families run in a minimal
harness, the same for all the methods, which adds little strategy of its own; the
concurrent examples of \S\ref{sec:conc-examples}, which are isolated and
long, run in the Muse Code harness, which compacts its context. 

Our results support the hypothesis symbolic proof techniques do confer an efficiency advantage over and above plain embedding of semantics in Lean, and this advantage seems to be more pronounced for concurrent programs. But, our results are preliminary in nature, and we encourage the research community to join us in investigating the best ways to leverage LLMs to perform scalable reasoning about programs. The whole project is made available
to everyone, and it is easy to change the harness and the model.

This paper is a companion to an open sourcing announcement from \cite{code-proof-for-everybody}, which also describes our work on ways to apply LHL to real code.
These ways concern different choices for how to obtain the semantics of program states and of instructions -- by using a standard semantics (CompCert), by using an LLM to generate the semantics, and by mapping  a program  directly into LHL -- each with different levels of assurance and of ease and breadth of application.  The research in this report supports all of these efforts.

\section{The \LHL{} framework}\label{sec:lhl}

\paragraph{Language.}
Programs are written in \LHL{} (Leanified Hoare Logic), a core imperative
language (Figure~\ref{fig:syntax}) with procedures, global scalars and arrays,
unbounded integers\footnote{The expression language also includes unary minus
and fixed-width bit-vector operations, with signed and unsigned comparisons,
which compute through Lean's \lean{BitVec}. They are there to treat the SV-COMP
benchmarks more easily.}, and no heap or aliasing. It is meant to be minimal, but
also a convenient target for translating high-level source programs, such as some
of the C programs of the SV-COMP competition~\citep{svcomp}. We take our
inspiration from Hoare's original paper, and  follow the example of Boogie~\citep{boogie,leino:boogie2} by adding \texttt{havoc},
\texttt{assume} and \texttt{assert} commands. We use structured commands instead of
control-flow graphs, and we add a \texttt{return} that interrupts the procedure at
once: a C function with several exit points then translates without restructuring
its control flow, and \texttt{return} $e$ hands a value back to the caller (a
\texttt{call} with an assignment). \texttt{havoc} $x$ assigns an arbitrary integer
to $x$, which models a nondeterministic input. \texttt{assert} $b$ raises a fault
when $b$ is false: it translates an assertion inserted by the user, or a safety
check introduced by the source language. \texttt{assume} $b$ blocks the execution
when $b$ is false, which discards the paths that violate a hypothesis, for instance
on the bounds of an interactive input; a blocked execution is not an error, unlike a
failed \texttt{assert}.

\paragraph{Syntax and semantics.}
Figure~\ref{fig:syntax} gives the syntax, and Figure~\ref{fig:quicksort} a
program written in it. Identifiers have three distinct
types, so that every reference says which store it targets: $\mathit{Var}$ for
the local variables $x$ (a parameter or a local of the running procedure),
$\mathit{GVar}$ for the global scalars $g$, and $\mathit{GAVar}$ for the global
arrays $a$. Arrays exist only in the global state. The semantics is a big-step
judgment $\prog \vdash \langle c, \sigma\rangle \Downarrow o$: running the command $c$
from the state $\sigma$, in the program $\prog$, terminates with the
outcome $o$. A state is a pair $\sigma = \langle\gamma, \lambda\rangle$ of a
global state $\gamma$ and a valuation $\lambda : \mathit{Var} \to \mathbb{Z}$ of the
locals of the running procedure; $\mathit{State}$ is the set of states. The global state $\gamma = (\rho, \alpha)$
holds the values $\rho : \mathit{GVar} \to \mathbb{Z}$ of the global scalars and the
arrays $\alpha : \mathit{GAVar} \to \mathbb{Z}^*$, which map each array name to the finite
list of its cells. The array $a$ has length $|\alpha(a)|$, and a read or a write at
an index $n$ outside $[0, |\alpha(a)|)$ is a fault. For a function $f$, we write $f[x \mapsto v]$ for the function that maps $x$
to $v$ and agrees with $f$ elsewhere, $f[x_1, \ldots, x_n \mapsto v]$ for
$f[x_1 \mapsto v] \ldots [x_n \mapsto v]$, and $f[\bar x \mapsto \bar v]$ for the update
of each $x_i$ by $v_i$. We write $\sigma[x \mapsto v]$ for
$\langle\gamma, \lambda[x \mapsto v]\rangle$, and $\sigma[g \mapsto v]$ for
$\langle(\rho[g \mapsto v], \alpha), \lambda\rangle$, the update of a global scalar.
An outcome is
\[
\begin{array}{r@{\ }c@{\ }l@{\qquad}l}
e & ::= & \mathsf{ok}\ \sigma \mid \mathsf{ret}\ \mathit{mv}\ \sigma &
  \mathit{mv} \in \mathbb{Z} \cup \{\bot\} \\
o & ::= & e \mid \mathsf{error}\ k & k \in \mathit{Fault}
\end{array}
\]
that is, either an \emph{exit} $e$, in the set $\mathit{Exit}$, which is a final state
($\mathsf{ok}$) or a state reached by an early return that carries an optional value
($\mathsf{ret}$), or a fault $k$ ($\mathsf{error}$). An outcome is thus an exit or a
fault: the exits are the outcomes that are not faults. $\mathit{Fault}$ is the set of the
seven kinds of fault: $\mathsf{divByZero}$ and $\mathsf{modByZero}$ (a division or
a remainder by zero), $\mathsf{oobRead}$ and $\mathsf{oobWrite}$ (an
out-of-bounds read or write), $\mathsf{assertFailed}$ (a failed assertion),
$\mathsf{noReturnValue}$ (a call that expects a value, to a procedure that
returns none) and $\mathsf{undefinedProc}$ (a call of a name that the program
does not define). Expressions are evaluated by $\llbracket e\rrbracket\sigma$
(Figure~\ref{fig:expr}), which gives a value or a fault.

The rules for commands (Figure~\ref{fig:lhl}) are the usual ones. An assignment
evaluates its expression and
updates the variable; a sequence runs the second command from the state left by
the first; a conditional runs the branch that its guard selects; a loop, when
its guard holds, runs the body and then the loop again from the new state. A
\texttt{return} gives the exit $\mathsf{ret}$, which skips the rest of the
enclosing sequences and loops (\textsc{seq-ret}, \textsc{while-ret}) until it
reaches the procedure boundary, where a call consumes it. A call evaluates the
arguments and runs the body of the callee in a state made of the caller's
globals and a fresh valuation of the locals, in which the parameters are bound
to the arguments and every other local is zero. When the body exits, the caller
resumes with the globals that the callee left and its own locals; a call with an
assignment also receives the returned value.

Figure~\ref{fig:lhl-faults} gives the rules that produce faults and pass them
on: a fault in an expression, in the index or the value of a store, in a guard,
or in a callee ends the whole execution with that fault, and so does a failed
assertion, a call of an undefined procedure, or a call that expects a value
from a procedure that returns none. We could not model
faults as stuck executions, that is, executions without an outcome, because
\texttt{assume} must not be an error. The assumption \texttt{assume} $b$ blocks
the executions in which $b$ is false: they are discarded, and not counted as
violations. This is why \texttt{assume} has a rule only when its guard holds, so
that an execution that reaches a false assumption is stuck. It is the only
source of stuck executions.

\begin{figure}[!tbp]
\centering
\small
\[
\begin{array}{@{}l@{\ }c@{\ }l@{}}
e & ::= & n \mid x \mid g \mid a[e] \mid e + e \mid e - e \mid e \times e \mid e \mathbin{/} e \mid e \mathbin{\%} e \\
b & ::= & \kw{true} \mid \kw{false} \mid e \bowtie e \mid \neg b \mid b \wedge b \mid b \vee b \\
\mathit{bc} & ::= & \kw{skip} \mid x := e \mid g := e \mid a[e] := e \mid \kw{havoc}\ x \mid \kw{havoc}\ g \mid \kw{assert}\ b \mid \kw{assume}\ b \\
  & \mid & \kw{return} \mid \kw{return}\ e \mid \kw{call}\ p(e_1,\dots,e_n) \mid x := \kw{call}\ p(e_1,\dots,e_n) \\
c & ::= & \mathit{bc} \mid c \mathbin{;} c \mid \kw{if}\ b\ \kw{then}\ c\ \kw{else}\ c
  \mid \kw{while}\ b\ \kw{do}\ c \\
\mathit{proc} & ::= & p(\bar x)\ \kw{locals}\ \bar y\ \{\, c \,\} \\
\mathit{prog} & ::= & \kw{globals}\ \bar g\ \ \kw{arrays}\ a_1[e_1], \dots, a_m[e_m]\ \ \mathit{proc}\ \dots\ \mathit{proc}\ \ \kw{main}\ p
\end{array}
\]
\caption{Syntax of \LHL{}. Meta-variables: $n$ is an integer literal; $x$ and $y$
are local variables of type $\mathit{Var}$ (a parameter and a local, in one
namespace), $g$ is a global scalar of type $\mathit{GVar}$ and $a$ a global array
of type $\mathit{GAVar}$; $p$ is the name of a
procedure; $e$, $b$ and $c$ are an integer expression, a Boolean expression and
a command; a \emph{basic command} $\mathit{bc}$ is a command with no sub-command,
and the other commands are built from commands by $\mathbin{;}$, $\kw{if}$ and
$\kw{while}$; $\bowtie$ ranges over $=$, $\neq$, $<$, $\le$, $>$ and $\ge$; an
overline denotes a list. The expression $a[e]$ reads the cell $e$
of the array $a$. A procedure has parameters $\bar x$, local variables $\bar y$
and a body $c$. A program declares integer globals, arrays with their sizes (an
expression over the globals), procedures, and the entry point \texttt{main}. $\prog$
ranges over programs.}
\label{fig:syntax}
\end{figure}

\begin{figure}[!tbp]
\centering
\begin{lstlisting}[style=lhl]
globals n    arrays a[n], stk[2n+4]
quicksort() locals sp, hi, lo, piv, s, q, t, pp {
  sp := 0;
  if n > 1 then { stk[0] := 0; stk[1] := n-1; sp := 2 } else skip;
  while sp > 0 do {
    hi := stk[sp-1]; lo := stk[sp-2]; sp := sp-2;
    if lo < hi then {
      piv := a[hi]; s := lo-1; q := lo;
      while q < hi do {
        if a[q] <= piv then { s := s+1; t := a[s]; a[s] := a[q]; a[q] := t }
        else skip;
        q := q+1
      };
      t := a[s+1]; a[s+1] := a[hi]; a[hi] := t;
      pp := s+1;
      stk[sp] := lo;   stk[sp+1] := pp-1; sp := sp+2;
      stk[sp] := pp+1; stk[sp+1] := hi;   sp := sp+2
    } else skip
  }
}
main quicksort
\end{lstlisting}
\smallskip

\small
\begin{tabular}{@{}r@{\ }c@{\ }l@{}}
$\mathit{pre}(\langle(\rho,\alpha),\lambda\rangle)$ & $=$ &
  $0 \le \rho(n) \wedge |\alpha(a)| = \rho(n) \wedge |\alpha(\mathit{stk})| = 2\rho(n)+4$ \\
$\mathit{post}(\langle(\rho_0,\alpha_0),\lambda_0\rangle,\ \mathsf{ok}\ \langle(\_,\alpha),\_\rangle)$ & $=$ &
  $\mathsf{sorted}(\alpha(a)) \wedge \mathsf{perm}(\alpha(a),\ \alpha_0(a))$ \\
\end{tabular}
\caption{The program quickSortIter, in the syntax of Figure~\ref{fig:syntax}: quicksort
without recursion, the ranges still to sort being kept on an explicit stack, the
array \texttt{stk}. Braces group commands. Below the program, its specification:
the precondition on the initial state, and the postcondition relating the initial
state to the exit.}
\label{fig:quicksort}
\end{figure}

\begin{figure}[!tbp]
\centering
\small
\[
\begin{array}{@{}r@{\ }c@{\ }l@{}}
\eval{n}{\sigma} &=& \ok\ n \\
\eval{x}{\sigma} &=& \ok\ \lambda(x) \\
\eval{g}{\sigma} &=& \ok\ \rho(g) \\
\eval{a[e]}{\sigma} &=& \mathbf{let}\ i \leftarrow \eval{e}{\sigma}\ \mathbf{in}\\
  & & \quad \mathbf{if}\ 0 \le i < |\alpha(a)|\ \mathbf{then}\ \ok\ \alpha(a)[i]\ \mathbf{else}\ \err\ \mathsf{oobRead} \\
\eval{e_1 \oplus e_2}{\sigma} &=& \mathbf{let}\ v_1 \leftarrow \eval{e_1}{\sigma}\ \mathbf{in}\ \mathbf{let}\ v_2 \leftarrow \eval{e_2}{\sigma}\ \mathbf{in}\ \ok\ (v_1 \oplus v_2) \\
\eval{e_1 \oslash e_2}{\sigma} &=& \mathbf{let}\ v_1 \leftarrow \eval{e_1}{\sigma}\ \mathbf{in}\ \mathbf{let}\ v_2 \leftarrow \eval{e_2}{\sigma}\ \mathbf{in}\\
  & & \quad \mathbf{if}\ v_2 = 0\ \mathbf{then}\ \err\ k_\oslash\ \mathbf{else}\ \ok\ (v_1 \oslash v_2) \\
\eval{\kw{true}}{\sigma} &=& \ok\ \mathsf{true} \\
\eval{\kw{false}}{\sigma} &=& \ok\ \mathsf{false} \\
\eval{e_1 \bowtie e_2}{\sigma} &=& \mathbf{let}\ v_1 \leftarrow \eval{e_1}{\sigma}\ \mathbf{in}\ \mathbf{let}\ v_2 \leftarrow \eval{e_2}{\sigma}\ \mathbf{in}\ \ok\ (v_1 \bowtie v_2) \\
\eval{\neg b}{\sigma} &=& \mathbf{let}\ v \leftarrow \eval{b}{\sigma}\ \mathbf{in}\ \ok\ (\neg v) \\
\eval{b_1 \wedge b_2}{\sigma} &=& \mathbf{let}\ v \leftarrow \eval{b_1}{\sigma}\ \mathbf{in}\\
  & & \quad \mathbf{if}\ v\ \mathbf{then}\ \eval{b_2}{\sigma}\ \mathbf{else}\ \ok\ \mathsf{false} \\
\eval{b_1 \vee b_2}{\sigma} &=& \mathbf{let}\ v \leftarrow \eval{b_1}{\sigma}\ \mathbf{in}\\
  & & \quad \mathbf{if}\ v\ \mathbf{then}\ \ok\ \mathsf{true}\ \mathbf{else}\ \eval{b_2}{\sigma}
\end{array}
\]
\caption{Evaluation of expressions, $\eval{e}{\sigma}$ with $\sigma = \langle(\rho,
\alpha), \lambda\rangle$, defined by recursion on the expression. It is a total function: it
gives an integer, a Boolean, or a fault. The notation
$\mathbf{let}\ v \leftarrow r\ \mathbf{in}\ r'$ gives $r'$, with $v$ the value
of $r$, if $r = \ok\ v$, and gives the fault $r$ otherwise; so a fault in an
operand is the result, the left operand being evaluated first. The arguments of a
call are evaluated from left to right in the same way, the first fault winning, and
$\eval{\bar e}{\sigma}$ is the list of their values. The operator
$\oplus$ ranges over $+$, $-$ and $\times$; $\oslash$ over $/$ and $\%$, which
are the Euclidean division and remainder of Lean ($-7 / 2 = -4$), with the fault
$k_\oslash$ equal to $\mathsf{divByZero}$ for $/$ and to $\mathsf{modByZero}$
for $\%$; $\bowtie$ over the six comparisons. The conjunction and the
disjunction short-circuit: the right operand is not evaluated when the left one
decides, which makes a guarded array read well defined.}
\label{fig:expr}
\end{figure}

\begin{figure}[!tbp]
\centering
\small
\begin{mathpar}
\scriptsize
\mprset{sep=1em, vskip=0.6ex}
\inferrule*[right=skip]{ }{\bs{\kw{skip}}{\sigma}{\ok\ \sigma}}
\and
\inferrule*[right=havoc]{v \in \mathbb{Z}}{\bs{\kw{havoc}\ x}{\sigma}{\ok\ \sigma[x \mapsto v]}}
\and
\inferrule*[right=assign]
  {\eval{e}{\sigma} = \ok\ v}
  {\bs{x := e}{\sigma}{\ok\ \sigma[x \mapsto v]}}
\and
\inferrule*[right=store]
  {\eval{i}{\sigma} = \ok\ n \\ \eval{e}{\sigma} = \ok\ v \\ \writearr{\sigma}{a}{n}{v} = \ok\ \sigma'}
  {\bs{a[i] := e}{\sigma}{\ok\ \sigma'}}
\and
\inferrule*[right=assert]
  {\eval{b}{\sigma} = \ok\ \mathsf{true}}
  {\bs{\kw{assert}\ b}{\sigma}{\ok\ \sigma}}
\and
\inferrule*[right=assume]
  {\eval{b}{\sigma} = \ok\ \mathsf{true}}
  {\bs{\kw{assume}\ b}{\sigma}{\ok\ \sigma}}
\and
\inferrule*[right=ret]{ }{\bs{\kw{return}}{\sigma}{\retn\ \bot\ \sigma}}
\and
\inferrule*[right=retv]
  {\eval{e}{\sigma} = \ok\ v}
  {\bs{\kw{return}\ e}{\sigma}{\retn\ v\ \sigma}}
\and
\inferrule*[right=seq]
  {\bs{c_1}{\sigma}{\ok\ \sigma'} \\ \bs{c_2}{\sigma'}{o}}
  {\bs{c_1 ; c_2}{\sigma}{o}}
\and
\inferrule*[right=seq-ret]
  {\bs{c_1}{\sigma}{\retn\ \mathit{mv}\ \sigma'}}
  {\bs{c_1 ; c_2}{\sigma}{\retn\ \mathit{mv}\ \sigma'}}
\and
\inferrule*[right=if-true]
  {\eval{b}{\sigma} = \ok\ \mathsf{true} \\ \bs{c_1}{\sigma}{o}}
  {\bs{\kw{if}\ b\ \kw{then}\ c_1\ \kw{else}\ c_2}{\sigma}{o}}
\and
\inferrule*[right=if-false]
  {\eval{b}{\sigma} = \ok\ \mathsf{false} \\ \bs{c_2}{\sigma}{o}}
  {\bs{\kw{if}\ b\ \kw{then}\ c_1\ \kw{else}\ c_2}{\sigma}{o}}
\and
\inferrule*[right=while-false]
  {\eval{b}{\sigma} = \ok\ \mathsf{false}}
  {\bs{\kw{while}\ b\ \kw{do}\ c}{\sigma}{\ok\ \sigma}}
\and
\inferrule*[right=while-true]
  {\eval{b}{\sigma} = \ok\ \mathsf{true} \\ \bs{c}{\sigma}{\ok\ \sigma'} \\ \bs{\kw{while}\ b\ \kw{do}\ c}{\sigma'}{o}}
  {\bs{\kw{while}\ b\ \kw{do}\ c}{\sigma}{o}}
\and
\inferrule*[right=while-ret]
  {\eval{b}{\sigma} = \ok\ \mathsf{true} \\ \bs{c}{\sigma}{\retn\ \mathit{mv}\ \sigma'}}
  {\bs{\kw{while}\ b\ \kw{do}\ c}{\sigma}{\retn\ \mathit{mv}\ \sigma'}}
\and
\inferrule*[right=call]
  {\eval{\bar e}{\sigma} = \ok\ \bar v \\ \prog(p) = \mathit{pr} \\
   \bs{\mathit{pr}.\mathit{body}}{\mathsf{enter}(\gamma, \mathit{pr}, \bar v)}{\mathit{ex}\ \langle\gamma', \lambda'\rangle}}
  {\bs{\kw{call}\ p(\bar e)}{\langle\gamma, \lambda\rangle}{\ok\ \langle\gamma', \lambda\rangle}}
\and
\inferrule*[right=call-val]
  {\eval{\bar e}{\sigma} = \ok\ \bar v \\ \prog(p) = \mathit{pr} \\
   \bs{\mathit{pr}.\mathit{body}}{\mathsf{enter}(\gamma, \mathit{pr}, \bar v)}{\retn\ v\ \langle\gamma', \lambda'\rangle}}
  {\bs{x := \kw{call}\ p(\bar e)}{\langle\gamma, \lambda\rangle}{\ok\ \langle\gamma', \lambda[x \mapsto v]\rangle}}
\end{mathpar}
\caption{Big-step semantics of \LHL{}, without the rules that propagate a
fault (Figure~\ref{fig:lhl-faults}). The rule \textsc{assign} is the same for a
global scalar $g := e$, which updates $\rho$. $\prog(p)$ is the procedure of $\prog$ called $p$. The function $\mathsf{write}(\sigma, a, n, v)$
writes an array cell, or faults if $n$ is out of bounds. For a procedure
$\mathit{pr} = p(\bar x)\ \kw{locals}\ \bar y\ \{\, c \,\}$, we write
$\mathit{pr}.\mathit{body} = c$ and
$\mathsf{enter}(\gamma, \mathit{pr}, \bar v) = \langle\gamma,\ \lambda_0[\bar x \mapsto \bar v]\rangle$,
where $\lambda_0$ is zero everywhere: the callee starts with the caller's globals
and a fresh valuation of the locals. In \textsc{call}, $\mathit{ex}$ stands for $\ok$ or
$\retn\ \mathit{mv}$: the caller resumes with the globals $\gamma'$ that the callee
left and its own locals $\lambda$, whether the body fell through or returned.
There is no rule for \texttt{assume} $b$ when $b$ is false, so that an
execution that reaches it has no outcome.}
\label{fig:lhl}
\end{figure}

\begin{figure}[!tbp]
\centering
\mprset{sep=1em, vskip=0.6ex}
\begin{mathpar}
\scriptsize
\mprset{sep=1em, vskip=0.6ex}
\inferrule*[right=assign-err]
  {\eval{e}{\sigma} = \err\ k}
  {\bs{x := e}{\sigma}{\err\ k}}
\and
\inferrule*[right=store-err-idx]
  {\eval{i}{\sigma} = \err\ k}
  {\bs{a[i] := e}{\sigma}{\err\ k}}
\and
\inferrule*[right=store-err-val]
  {\eval{i}{\sigma} = \ok\ n \\ \eval{e}{\sigma} = \err\ k}
  {\bs{a[i] := e}{\sigma}{\err\ k}}
\and
\inferrule*[right=store-err-bound]
  {\eval{i}{\sigma} = \ok\ n \\ \eval{e}{\sigma} = \ok\ v \\ \writearr{\sigma}{a}{n}{v} = \err\ k}
  {\bs{a[i] := e}{\sigma}{\err\ k}}
\and
\inferrule*[right=assert-false]
  {\eval{b}{\sigma} = \ok\ \mathsf{false}}
  {\bs{\kw{assert}\ b}{\sigma}{\err\ \mathsf{assertFailed}}}
\and
\inferrule*[right=assert-err]
  {\eval{b}{\sigma} = \err\ k}
  {\bs{\kw{assert}\ b}{\sigma}{\err\ k}}
\and
\inferrule*[right=assume-err]
  {\eval{b}{\sigma} = \err\ k}
  {\bs{\kw{assume}\ b}{\sigma}{\err\ k}}
\and
\inferrule*[right=retv-err]
  {\eval{e}{\sigma} = \err\ k}
  {\bs{\kw{return}\ e}{\sigma}{\err\ k}}
\and
\inferrule*[right=seq-err]
  {\bs{c_1}{\sigma}{\err\ k}}
  {\bs{c_1 ; c_2}{\sigma}{\err\ k}}
\and
\inferrule*[right=if-err]
  {\eval{b}{\sigma} = \err\ k}
  {\bs{\kw{if}\ b\ \kw{then}\ c_1\ \kw{else}\ c_2}{\sigma}{\err\ k}}
\and
\inferrule*[right=while-err-guard]
  {\eval{b}{\sigma} = \err\ k}
  {\bs{\kw{while}\ b\ \kw{do}\ c}{\sigma}{\err\ k}}
\and
\inferrule*[right=while-err-body]
  {\eval{b}{\sigma} = \ok\ \mathsf{true} \\ \bs{c}{\sigma}{\err\ k}}
  {\bs{\kw{while}\ b\ \kw{do}\ c}{\sigma}{\err\ k}}
\and
\inferrule*[right=call-err-args]
  {\eval{\bar e}{\sigma} = \err\ k}
  {\bs{\kw{call}\ p(\bar e)}{\sigma}{\err\ k}}
\and
\inferrule*[right=call-undef]
  {\eval{\bar e}{\sigma} = \ok\ \bar v \\ \prog(p)\ \text{undefined}}
  {\bs{\kw{call}\ p(\bar e)}{\sigma}{\err\ \mathsf{undefinedProc}}}
\and
\inferrule*[right=call-err-body]
  {\eval{\bar e}{\sigma} = \ok\ \bar v \\ \prog(p) = \mathit{pr} \\ \bs{\mathit{pr}.\mathit{body}}{\mathsf{enter}(\gamma, \mathit{pr}, \bar v)}{\err\ k}}
  {\bs{\kw{call}\ p(\bar e)}{\langle\gamma, \lambda\rangle}{\err\ k}}
\and
\inferrule*[right=call-no-value]
  {\eval{\bar e}{\sigma} = \ok\ \bar v \\ \prog(p) = \mathit{pr} \\
   \bs{\mathit{pr}.\mathit{body}}{\mathsf{enter}(\gamma, \mathit{pr}, \bar v)}{\mathit{ex}\ \langle\gamma', \lambda'\rangle} \\ \mathit{ex} \neq \retn\ v}
  {\bs{x := \kw{call}\ p(\bar e)}{\langle\gamma, \lambda\rangle}{\err\ \mathsf{noReturnValue}}}
\end{mathpar}
\caption{The \LHL{} big-step semantics, continued: the rules that propagate a
fault. There is one rule per place where a fault can arise or be
passed on, so that a fault is an outcome, not a missing derivation. The
rules for a global assignment and for a call with an assignment are the same as
\textsc{assign-err}, \textsc{call-err-args}, \textsc{call-undef} and
\textsc{call-err-body}. In \textsc{call-no-value}, $\mathit{ex}$ stands for
$\ok$ or $\retn\ \bot$: the body fell through or returned no value.}
\label{fig:lhl-faults}
\end{figure}

\begin{figure}[!tbp]
\centering
\small
\[
\mathit{size}_\prog(a, \sigma) =
\begin{cases}
n & \text{if } a = a_i,\ \eval{e_i}{\sigma} = \ok\ n \text{ and } n \ge 0 \\
0 & \text{otherwise}
\end{cases}
\]
\[
\mathsf{InitState}(\prog) = \bigl\{\, \sigma = \langle(\rho, \alpha), \lambda_0\rangle \ \bigm|\
  \rho : \mathit{GVar} \to \mathbb{Z},\ \alpha : \mathit{GAVar} \to \mathbb{Z}^*,\
  \forall a.\ |\alpha(a)| = \mathit{size}_\prog(a, \sigma) \,\bigr\}
\]
\[
\begin{array}{r@{\ }c@{\ }l}
\mathsf{Safe}_\prog(c, \sigma, Q) &=& \forall o.\ \prog \vdash \config{c}{\sigma} \Downarrow o \Rightarrow
  \exists e \in \mathit{Exit}.\ o = e \wedge Q(e) \\
\mathsf{Holds}(\mathit{pre}, \mathit{post}, \prog) &=& \prog(\texttt{main}) = \mathit{pr}\ \wedge {}\\
  & & \forall \sigma_0 \in \mathsf{InitState}(\prog).\ \mathit{pre}(\sigma_0) \Rightarrow
  \mathsf{Safe}_\prog(\mathit{pr}.\mathit{body}, \sigma_0, \mathit{post}(\sigma_0))
\end{array}
\]
\[
\begin{array}{r@{\ }c@{\ }l}
\mathsf{ProcHolds}(\mathit{pre}_p, \mathit{post}_p, \prog, p) &=& \prog(p) = \mathit{pr}\ \wedge
  \forall \gamma, \bar v.\ |\bar v| = |\mathit{pr}.\mathit{params}| \wedge
  \mathit{pre}_p(\gamma, \bar v) \Rightarrow {}\\
  & & \forall o.\ \prog \vdash \config{\mathit{pr}.\mathit{body}}{\mathsf{enter}(\gamma, \mathit{pr}, \bar v)}
  \Downarrow o \Rightarrow {}\\
  & & \quad \exists e \in \mathit{Exit}.\ o = e \wedge \mathit{post}_p(\gamma, \bar v)(e)
\end{array}
\]
\caption{The initial states of a program $\prog = (\bar g,\ a_1[e_1], \dots, a_m[e_m],
\dots)$, the safe execution of a command, and the satisfaction of a specification and of a
contract.}
\label{fig:run}
\end{figure}

\paragraph{Specifications.}
A specification is a pair $(\mathit{pre}, \mathit{post})$ with
$\mathit{pre} \subseteq \mathit{State}$ and
$\mathit{post} \subseteq \mathit{State} \times \mathit{Exit}$, where $\mathit{State}$ and
$\mathit{Exit}$ are the sets of states and of exits defined above: a precondition on the
initial state, and a postcondition relating the initial state to an exit of
\texttt{main}, that is, to its final state and to the value it returned if any.
Figure~\ref{fig:quicksort} gives one for a sorting program. We write
$\mathit{pre}(\sigma)$ for $\sigma \in \mathit{pre}$, and $\mathit{post}(\sigma_0)$
for the set of exits $\{\, e \mid (\sigma_0, e) \in \mathit{post} \,\}$, which is a
predicate on exits.

Figure~\ref{fig:run} defines the initial states of a program, the safe execution
of a command and the satisfaction of a specification. A program starts from an
initial state: the values of the globals and the cells of the arrays are
arbitrary, the length of an array is the one that its size expression gives, which
may depend on the globals, and the locals are zero ($\lambda_0$ is the valuation
that is zero everywhere). The execution of a command is \emph{safe} for a predicate
$Q$ on exits when no execution of the command faults and every exit that it
reaches satisfies $Q$; a fault is never an exit, so no postcondition can hold of it.
A program $\prog$ meets a specification, written
$\triple{\mathit{pre}}{\prog}{\mathit{post}}$ and defined as
$\mathsf{Holds}(\mathit{pre}, \mathit{post}, \prog)$, when \texttt{main}, which takes no
argument, run from \emph{every} initial state that the precondition admits, does not
fault and ends, if it terminates, in an exit that satisfies the postcondition.
Returning from \texttt{main} and falling off the end of its body are both a normal
termination. This is \emph{safe partial correctness}: divergence is allowed, faults
are not. The initial state is not chosen: a proof treats an arbitrary one, and
only knows what the precondition and the sizes of the arrays say about it, while a
refutation exhibits one from which \texttt{main} faults or violates the
postcondition.

\paragraph{Contracts.}
Procedures have specifications of their own, which we call contracts. A contract
is a pair $(\mathit{pre}, \mathit{post})$ with
$\mathit{pre} \subseteq \mathit{InitialState}$ and
$\mathit{post} \subseteq \mathit{InitialState} \times \mathit{Exit}$, where
$\mathit{InitialState} = \mathit{GlobalState} \times \mathbb{Z}^*$ is the type of
the \emph{initial state of a call}, the pair $(\gamma, \bar v)$ of the caller's
globals and the argument values, so that a contract does not depend on the
caller's locals. As for programs, we write $\mathit{post}(i)$ for the predicate on
exits that fixes the initial state $i$. A procedure $p$ meets its contract $(\mathit{pre}_p, \mathit{post}_p)$, written
$\mathsf{ProcHolds}(\mathit{pre}_p, \mathit{post}_p, \prog, p)$ in Figure~\ref{fig:run},
when, for every call with the declared number of arguments whose initial state
$(\gamma, \bar v)$ satisfies $\mathit{pre}_p$, every execution of its body from the
entry state $\mathsf{enter}(\gamma, \mathit{pr}, \bar v)$ ends in an exit that
satisfies $\mathit{post}_p(\gamma, \bar v)$: it is safe, in the sense of
$\mathsf{Safe}$.

\section{\LHL{} in Lean}\label{sec:lean}

\paragraph{Programs.}
\LHL{} is a \emph{deep embedding} in Lean: a
program is a value of an inductive type, and its semantics is an inductive
predicate, also defined in Lean (here $F$ is the procedure table of the program).
\begin{lstlisting}[style=lean]
inductive Cmd where
  | skip : Cmd
  | lassign : Var → Expr → Cmd
  | seq : Cmd → Cmd → Cmd
  | whileDo : BExpr → Cmd → Cmd
  | ...

inductive BigStep (F : ProcTable) :
    Cmd → State → Except Fault Exit → Prop where
  | lassign_ok : evalExpr e σ = .ok v →
      BigStep F (.lassign x e) σ (.ok (.ok (σ.updLocal x v)))
  | while_true_ok : evalBExpr b σ = .ok true →
      BigStep F c σ (.ok (.ok σ')) →
      BigStep F (.whileDo b c) σ' o →
      BigStep F (.whileDo b c) σ o
  | ...
\end{lstlisting}
The inductive predicate has 39 constructors, one per rule of
Figures~\ref{fig:lhl} and~\ref{fig:lhl-faults}, with the assignments to locals and
to globals, and the calls with and without a value, counted apart.
We also define a fuel-bounded interpreter. It stops with \lean{outOfFuel} when the
fuel runs out, with \lean{blocked} on a false \texttt{assume}, and it reads the
choices of \texttt{havoc} from an oracle, a list of integers. It is proved sound
for the judgment, and complete: every derivation is a run, for some fuel and some
oracle.
\begin{lstlisting}[style=lean]
def run : Nat → ProcTable → Cmd → State → List Int → Res := ...

theorem run_sound :
    run n F c σ hs = .done (o, hs') → BigStep F c σ o

theorem bigStep_iff_run :
    BigStep F c σ o ↔
      ∃ n hs hs', run n F c σ hs = .done (o, hs')
\end{lstlisting}

\paragraph{Specifications.}
Assertions are \emph{shallow}: Lean predicates on states, so that they may use
the whole of Lean. A specification is a \emph{record}, a value
\lean{\{ pre := ..., post := ... \}} of a structure with two fields, and a
procedure contract is a record of the same kind over the initial state of a call.
\begin{lstlisting}[style=lean]
structure Spec where
  pre : State → Prop
  post : State → Exit → Prop

abbrev InitialState := GlobalState × List Int   -- globals and arguments

structure Contract where
  pre : InitialState → Prop
  post : InitialState → Exit → Prop
\end{lstlisting}

\paragraph{The statement.}
In Lean, the semantic Hoare triple $\triple{\mathit{pre}}{\prog}{\mathit{post}}$
is defined as follows, with \lean{Safe} saying that no execution faults and that
every exit satisfies the postcondition:
\begin{lstlisting}[style=lean]
def Safe (F : ProcTable) (c : Cmd) (σ : State) (Q : Exit → Prop) : Prop :=
  ∀ o, BigStep F c σ o → ∃ e, o = .ok e ∧ Q e

def Holds (s : Spec) (prog : Program) : Prop :=
  ∃ proc, findProc prog.procs prog.main = some proc ∧
    ∀ σ₀, IsEntryState prog σ₀ → s.pre σ₀ →
      Safe prog.table proc.body σ₀ (s.post σ₀)
\end{lstlisting}
It is the statement that every proof method of Section~\ref{sec:methods} is
related to, and the only one that the kernel is ultimately asked to accept.

\paragraph{Why a deep embedding.}
Describing a program through its syntax tree and a semantics for the whole
language is called a deep embedding~\citep{boulton,wildmoser,gibbons}. A simpler
alternative, called a shallow embedding, translates the program directly into
functions in Lean that behave the same way, so no separate semantics is written
and Lean's own meaning of these functions is used. Proofs are then simpler, but at a
price. The approach is limited to programs whose behavior such functions can express
directly, and anything beyond them, such as unrestricted use of memory and pointers,
requires falling back on monadic programming to encode the effects. More seriously,
the translator joins the trusted base. There is no semantics of the source program
in Lean against which the kernel could check the translation, so the faithfulness of the
result rests entirely on a translator that grows complex as soon as the source language
has effects, and a mistake in it invalidates the proofs without any warning from Lean.
Aeneas~\citep{aeneas}, for example, translates programs in a subset of Rust into
functions in Lean in this way, relying on Rust's rules for ownership of memory, and
what its proofs say about the Rust program depends on that translation being correct. A
deep embedding is harder to work with, but a single semantics, stated once and open to
review, covers every program in the language, and the translator that remains only has
to produce syntax: the effects are not encoded in it, since the semantics gives them
their meaning. It works for every language that has a mechanised formal semantics. It can describe how a program runs and not only what
it computes. It can record, for instance, which memory the program
touches or which system calls it makes, and even what it costs, under a cost
model that we choose~\citep{moine:willitfit}.

\LHL{} is still too simple for these limits to matter: with no heap and no
concurrency, a shallow translation would be easy. Later, in Section~\ref{sec:excursion}, we
extend our formalism to account for concurrency, with an interleaving semantics and a
rely-guarantee logic defined on it.
An interesting research question is whether deep embedding of shallow embeddings will lead to more effective verification tools for real languages including concurrency, dynamic features, reflection, etc.

\section{Proof methods and tasks}\label{sec:methods}

This section describes the task pattern that the four methods share, and then the
methods themselves.

\subsection{Task pattern}

A task is a Lean file with a program, its specification, and two theorems, of
which exactly one is provable:
\begin{lstlisting}[style=lean]
import ...  -- the semantics, the lemmas and the proof rules of the method

-- !task @start
theorem prog_ok : Goal spec prog := by
  sorry

theorem prog_not_ok : ¬ Holds spec prog := by
  sorry
-- !task @end
\end{lstlisting}
The first theorem says that the program meets its specification, the second
that it does not. The negative goal is the same for every method,
$\neg\,$\lean{Holds spec prog}. The positive goal \lean{Goal} depends on the
method: \lean{Holds} itself for \textsc{opsem}, and for the three others a
predicate \lean{ProgramProvable} of the method, which says that the program has a
derivation in its logic (shown equivalent to
\lean{Holds} at the end of this section). The four methods differ only by this goal and by
what the file imports.

The agent decides which theorem is true, proves it, and deletes the other: both
would derive \lean{False}, so the label never leaks. The grader checks, in Lean
and not by reading text, that the file compiles without \lean{sorry}, that the
theorem depends only on the three standard axioms of Lean, and that its statement
is definitionally equal to the one handed out. A submission must not be able to
make these checks look at another constant: the grader finds the theorem through
the open namespaces, and elaborates the expected statement before any declaration
of the submission, so that no namespace can shadow the specification, the program
or \lean{Holds}.

The negative theorem is proved by exhibiting an
input on which, by running the program, it faults or breaks the
postcondition. The interpreter of Section~\ref{sec:lean} is there for that: it
computes the outcome of a run on the chosen input, and its soundness theorem
turns this computation into a derivation of the semantic judgment, from which the
negated statement follows.

\subsection{\hsc{opsem}: reasoning directly on the semantics}

The goal is the semantic Hoare triple of Section~\ref{sec:lean}, \lean{Holds} itself:
from every initial state that satisfies the precondition, no execution faults and
every terminating one ends in an exit that satisfies the postcondition. The agent gets the definitions of the language and of its
semantics, the notation, the interpreter with its soundness and refutation
lemmas, and a small library of data lemmas, and no lemma about the semantics. The
data lemmas are about lists, integers, the update of a function and the value of
each operator; none of them mentions evaluation, the judgment or \lean{Safe}.

This is a freestyle method: the agent is free to invent a proof method, and to
prove it sound before using it. This is how we came to add the \textsc{wp}
method (Section~\ref{sec:wp}): reading the trajectories, we saw agents executing the program
symbolically, state after state.

\subsection{\hsc{hoare}: deriving in a Hoare logic with procedure contracts}

The goal is a derivation, an inductive predicate, so the agent is forced to go
through the rules of the logic, which Figure~\ref{fig:hoare} gives. The judgment
$\prog \vdash_\Gamma \{A\}\ c\ \{Q\}$ reads: in the program $\prog$, with the
contracts $\Gamma$, from every state of $A$ the command $c$ does not fault, and
every exit that it reaches, by falling through or by returning, satisfies the
predicate $Q$ on exits. The rules are syntax-directed, one per command, and each
leaf rule states in its premise the evaluation facts (no fault, the value) and the
postcondition of the updated state. There is no consequence rule: consequence is
admissible, and the premises of the leaf rules already absorb it. The assertion
$\onok{R}{Q}$ of \textsc{ho-seq} and \textsc{ho-while} is $R$ on a fall-through
and $Q$ on a return, so that a return leaves the sequences and the loops at once.

\begin{figure}[!tbp]
\centering
\small
\begin{mathpar}
\scriptsize
\mprset{sep=1em, vskip=0.6ex}
\inferrule*[right=\textsc{ho-skip}]
  {\forall\sigma.\ A(\sigma) \Rightarrow Q(\ok\ \sigma)}
  {\hj{A}{\kw{skip}}{Q}}
\and
\inferrule*[right=\textsc{ho-assign}]
  {\forall\sigma.\ A(\sigma) \Rightarrow \exists v.\ \eval{e}{\sigma} = \ok\ v \wedge Q(\ok\ \sigma[x \mapsto v])}
  {\hj{A}{x := e}{Q}}
\and
\inferrule*[right=\textsc{ho-havoc}]
  {\forall\sigma.\ A(\sigma) \Rightarrow \forall v.\ Q(\ok\ \sigma[x \mapsto v])}
  {\hj{A}{\kw{havoc}\ x}{Q}}
\and
\inferrule*[right=\textsc{ho-assert}]
  {\forall\sigma.\ A(\sigma) \Rightarrow \eval{b}{\sigma} = \ok\ \mathsf{true} \wedge Q(\ok\ \sigma)}
  {\hj{A}{\kw{assert}\ b}{Q}}
\and
\inferrule*[right=\textsc{ho-assume}]
  {\forall\sigma.\ A(\sigma) \Rightarrow \exists w.\ \eval{b}{\sigma} = \ok\ w \wedge (w = \mathsf{true} \Rightarrow Q(\ok\ \sigma))}
  {\hj{A}{\kw{assume}\ b}{Q}}
\and
\inferrule*[right=\textsc{ho-ret}]
  {\forall\sigma.\ A(\sigma) \Rightarrow Q(\retn\ \bot\ \sigma)}
  {\hj{A}{\kw{return}}{Q}}
\and
\inferrule*[right=\textsc{ho-retv}]
  {\forall\sigma.\ A(\sigma) \Rightarrow \exists v.\ \eval{e}{\sigma} = \ok\ v \wedge Q(\retn\ v\ \sigma)}
  {\hj{A}{\kw{return}\ e}{Q}}
\and
\inferrule*[right=\textsc{ho-seq}]
  {\hj{A}{c_1}{\onok{R}{Q}} \\ \hj{R}{c_2}{Q}}
  {\hj{A}{c_1 ; c_2}{Q}}
\and
\inferrule*[right=\textsc{ho-if}]
  {\forall\sigma.\ A(\sigma) \Rightarrow \exists w.\ \eval{b}{\sigma} = \ok\ w \\
   \hj{A \wedge b}{c_1}{Q} \\ \hj{A \wedge \neg b}{c_2}{Q}}
  {\hj{A}{\kw{if}\ b\ \kw{then}\ c_1\ \kw{else}\ c_2}{Q}}
\and
\inferrule*[right=\textsc{ho-while}]
  {\forall\sigma.\ A(\sigma) \Rightarrow I(\sigma) \\
   \forall\sigma.\ I(\sigma) \Rightarrow \exists w.\ \eval{b}{\sigma} = \ok\ w \\
   \hj{I \wedge b}{c}{\onok{I}{Q}} \\
   \forall\sigma.\ I(\sigma) \wedge \neg b(\sigma) \Rightarrow Q(\ok\ \sigma)}
  {\hj{A}{\kw{while}\ b\ \kw{do}\ c}{Q}}
\and
\inferrule*[right=\textsc{ho-call}]
  {\begin{array}{l}
   \forall\sigma = \langle\gamma,\lambda\rangle.\ A(\sigma) \Rightarrow \exists \bar v.\ \eval{\bar e}{\sigma} = \ok\ \bar v \wedge \prog(p) \text{ defined} \wedge
   \mathit{pre}_p(\gamma, \bar v) \wedge {}\cr
   \quad \forall \mathit{ex}.\ \mathit{post}_p(\gamma, \bar v)(\mathit{ex}) \Rightarrow Q(\ok\ \langle\mathit{ex}.\gamma, \lambda\rangle)
   \end{array}}
  {\hj{A}{\kw{call}\ p(\bar e)}{Q}}
\end{mathpar}
\caption{The Hoare logic of \LHL{}, with $(\mathit{pre}_p, \mathit{post}_p) = \Gamma(p)$. $Q$ is a
predicate on exits. Assignments to globals and to arrays are similar to
\textsc{ho-assign}, the latter with the bounds asserted; a call with an
assignment is like \textsc{ho-call}, except that every exit that $\mathit{post}_p$ admits must
carry a value $v$, which $x$ receives. $\mathit{ex}.\gamma$ is the global state
of the exit $\mathit{ex}$. There is no frame condition: a
call keeps the caller's locals by construction, and what it does to the globals
is what its contract says.}
\label{fig:hoare}
\end{figure}

Recursion is Hoare's rule, as a definition: the contracts $\Gamma$ are valid when
every procedure $\mathit{pr} = \prog(p)$ is derivable under all of them, from its exact
entry state and under its own precondition: for every initial state $i = (\gamma,
\bar v)$ with $\mathit{pre}_p(i)$,
$\prog \vdash_\Gamma \{\lambda\sigma.\ \sigma = \mathsf{enter}(\gamma, \mathit{pr}, \bar v)\}\
\mathit{pr}.\mathit{body}\ \{\mathit{post}_p(i)\}$.
Discharging this once
licenses every call, and the \textsc{ho-call} rule never looks at a body. A program
meets its specification by derivation when $\prog(\texttt{main}) = \mathit{pr}$ and
there are valid contracts $\Gamma$ such that, for every initial state $\sigma_0$ that
satisfies the precondition,
$\prog \vdash_\Gamma \{\lambda\tau.\ \tau = \sigma_0\}\
\mathit{pr}.\mathit{body}\ \{\mathit{post}(\sigma_0)\}$.
This is \lean{ProgramProvable} for a \textsc{hoare} task. The agent supplies the loop invariants
and the contracts.

\subsection{\hsc{wp}: symbolic execution from a concrete state}\label{sec:wp}

The \textsc{wp} judgment is a pointwise variant of the Hoare logic:
$\sigma \in \WP_\Gamma\llbracket c\rrbracket\,Q$ says that from the
one concrete state $\sigma$, every execution of $c$ is safe and ends in an exit
that satisfies $Q$; it is a Hoare triple whose precondition is a single state.
Figure~\ref{fig:wp} gives its rules. They are the operational rules read
backwards, one per command and per evaluation outcome that a safe execution can
take: a premise names the value an expression evaluates to in $\sigma$, not a
guard over all states. A derivation is therefore a symbolic execution, whose case
splits are made in Lean, before the rule is applied, and whose only abstraction
points are the intermediate assertion of \textsc{wp-seq}, the loop invariant and the
contracts. There is no consequence rule, and a command that faults has no rule at
all. The goal of a \textsc{wp} task is that there are valid contracts $\Gamma$ (valid as for \textsc{hoare}, with
\textsc{wp} derivations) such that, for every initial state $\sigma_0$ that satisfies the precondition,
$\sigma_0 \in \WP_\Gamma\llbracket \mathit{pr}.\mathit{body}\rrbracket\,
\mathit{post}(\sigma_0)$, where $\mathit{pr}$ is the procedure \texttt{main}.

\begin{figure}[!tbp]
\centering
\small
\begin{mathpar}
\scriptsize
\mprset{sep=1em, vskip=0.6ex}
\inferrule*[right=\textsc{wp-skip}]{Q(\ok\ \sigma)}{\wj{\sigma}{\kw{skip}}{Q}}
\and
\inferrule*[right=\textsc{wp-assign}]
  {\eval{e}{\sigma} = \ok\ v \\ Q(\ok\ \sigma[x \mapsto v])}
  {\wj{\sigma}{x := e}{Q}}
\and
\inferrule*[right=\textsc{wp-havoc}]
  {\forall v.\ Q(\ok\ \sigma[x \mapsto v])}
  {\wj{\sigma}{\kw{havoc}\ x}{Q}}
\and
\inferrule*[right=\textsc{wp-store}]
  {\eval{i}{\sigma} = \ok\ n \\ \eval{e}{\sigma} = \ok\ v \\
   \mathsf{write}(\sigma, a, n, v) = \ok\ \sigma' \\ Q(\ok\ \sigma')}
  {\wj{\sigma}{a[i] := e}{Q}}
\and
\inferrule*[right=\textsc{wp-assert}]
  {\eval{b}{\sigma} = \ok\ \mathsf{true} \\ Q(\ok\ \sigma)}
  {\wj{\sigma}{\kw{assert}\ b}{Q}}
\and
\inferrule*[right=\textsc{wp-assume-true}]
  {\eval{b}{\sigma} = \ok\ \mathsf{true} \\ Q(\ok\ \sigma)}
  {\wj{\sigma}{\kw{assume}\ b}{Q}}
\and
\inferrule*[right=\textsc{wp-assume-false}]
  {\eval{b}{\sigma} = \ok\ \mathsf{false}}
  {\wj{\sigma}{\kw{assume}\ b}{Q}}
\and
\inferrule*[right=\textsc{wp-ret}]{Q(\retn\ \bot\ \sigma)}{\wj{\sigma}{\kw{return}}{Q}}
\and
\inferrule*[right=\textsc{wp-retv}]
  {\eval{e}{\sigma} = \ok\ v \\ Q(\retn\ v\ \sigma)}
  {\wj{\sigma}{\kw{return}\ e}{Q}}
\and
\inferrule*[right=\textsc{wp-seq}]
  {\wj{\sigma}{c_1}{\onok{M}{Q}} \\ \forall\tau \in M.\ \wj{\tau}{c_2}{Q}}
  {\wj{\sigma}{c_1 ; c_2}{Q}}
\and
\inferrule*[right=\textsc{wp-if-true}]
  {\eval{b}{\sigma} = \ok\ \mathsf{true} \\ \wj{\sigma}{c_1}{Q}}
  {\wj{\sigma}{\kw{if}\ b\ \kw{then}\ c_1\ \kw{else}\ c_2}{Q}}
\and
\inferrule*[right=\textsc{wp-if-false}]
  {\eval{b}{\sigma} = \ok\ \mathsf{false} \\ \wj{\sigma}{c_2}{Q}}
  {\wj{\sigma}{\kw{if}\ b\ \kw{then}\ c_1\ \kw{else}\ c_2}{Q}}
\and
\inferrule*[right=\textsc{wp-while}]
  {\sigma \in I \\ \forall\tau \in I.\ \exists w.\ \eval{b}{\tau} = \ok\ w \\
   \forall\tau \in I.\ \eval{b}{\tau} = \ok\ \mathsf{true} \Rightarrow \wj{\tau}{c}{\onok{I}{Q}} \\
   \forall\tau \in I.\ \eval{b}{\tau} = \ok\ \mathsf{false} \Rightarrow Q(\ok\ \tau)}
  {\wj{\sigma}{\kw{while}\ b\ \kw{do}\ c}{Q}}
\and
\inferrule*[right=\textsc{wp-call}]
  {\eval{\bar e}{\sigma} = \ok\ \bar v \\ \prog(p) \text{ defined} \\ \mathit{pre}_p(\gamma, \bar v) \\
   \forall \mathit{ex}.\ \mathit{post}_p(\gamma, \bar v)(\mathit{ex}) \Rightarrow Q(\ok\ \langle\mathit{ex}.\gamma, \lambda\rangle)}
  {\wj{\langle\gamma, \lambda\rangle}{\kw{call}\ p(\bar e)}{Q}}
\end{mathpar}
\medskip
\hrule
\medskip
\begin{mathpar}
\scriptsize
\mprset{sep=1em, vskip=0.6ex}
\inferrule*[right=\textsc{wp-seq-wp}]
  {\wj{\sigma}{c_1}{\onok{\{\tau \mid \wj{\tau}{c_2}{Q}\}}{Q}}}
  {\wj{\sigma}{c_1 ; c_2}{Q}}
\and
\inferrule*[right=\textsc{wp-assign-seq}]
  {\eval{e}{\sigma} = \ok\ v \\ \wj{\sigma[x \mapsto v]}{c}{Q}}
  {\wj{\sigma}{x := e ; c}{Q}}
\end{mathpar}
\caption{The \textsc{wp} rules of \LHL{}, with $(\mathit{pre}_p, \mathit{post}_p) = \Gamma(p)$. $Q$ is a
predicate on exits. The rules for a global assignment, and for a call with an
assignment, are like \textsc{wp-assign} and \textsc{wp-call}, the latter asking
that every exit that $\mathit{post}_p$ admits carries a value for $x$. A false
\texttt{assume} reaches no exit, so it owes nothing.
Below the line, two derived rules do the symbolic execution: \textsc{wp-seq-wp}
chooses $M := \{\tau \mid \wj{\tau}{c_2}{Q}\}$, the weakest
intermediate assertion, so that nothing has to be written; and \textsc{wp-assign-seq}
evaluates $e$ in $\sigma$ and continues from $\sigma[x \mapsto v]$.}
\label{fig:wp}
\end{figure}

\paragraph{\hsc{wp} against \hsc{hoare}, on one proof.}
Figure~\ref{fig:fact} compares the two interactive proofs of the same program,
factorial, in the tactic framework that we give the agent. Both need the same
invariant and the same one-step lemma on factorial. The difference is in the
assertions that the proof manipulates. In \textsc{hoare}, each assignment
introduces a substituted formula over an arbitrary state, and the substitutions
pile up around an unknown assertion until the loop fixes it. In \textsc{wp}, the
state is concrete: each assignment moves it forward, and the only thing written
by hand is the invariant. The benefit of such a \textsc{wp} variant for Hoare
reasoning is known in the interactive proof literature, for example in the Iris
framework in Rocq, especially when assertions are shallow embeddings, as here:
the code is deep, the specifications are shallow.

\begin{figure}[!tbp]
\centering
\small
\texttt{f = 1; i = 1; while (i <= n) \{ f = f * i; i = i + 1 \}}\quad
$0 \le n \Rightarrow f = n!$, with the invariant
$I = n = n_0 \wedge 1 \le i \le n_0 + 1 \wedge f = (i-1)!$
\medskip

\footnotesize
\begin{tabular}{@{}p{0.31\linewidth}p{0.63\linewidth}@{}}
\multicolumn{2}{@{}l@{}}{\textsc{wp}}\\
\hline
\lean{start} &
  $\sigma_0 \in \WP\llbracket\mathit{fact}\rrbracket\,\mathit{Post}$, with $0 \le n$ in the context \\
\lean{lassign_seq} ($f := 1$) &
  $\sigma_0[f \mapsto 1] \in \WP\llbracket i := 1\,;\,\mathtt{while}\ldots\rrbracket\,\mathit{Post}$ \\
\lean{lassign_seq} ($i := 1$) &
  $\sigma_1 \in \WP\llbracket\mathtt{while}\ldots\rrbracket\,\mathit{Post}$, with $\sigma_1 = \sigma_0[f, i \mapsto 1]$ \\
\lean{while} ($I$) &
  three goals: $\sigma_1 \in I$; \ $\sigma \in I,\ i \le n \Rightarrow \sigma \in \WP\llbracket f := f \cdot i\,;\, i := i+1\rrbracket\,I$; \ $\sigma \in I,\ i > n \Rightarrow \sigma \in \mathit{Post}$ \\
\lean{lassign_seq}, \lean{simp}, \lean{omega} &
  the three goals close: start $1 \le n+1 \wedge 1 = 0!$, body (one-step lemma), exit ($f = n!$) \\
\\
\multicolumn{2}{@{}l@{}}{\textsc{hoare}}\\
\hline
\lean{start} &
  $\{\,0 \le n \wedge \sigma = \sigma_0\}\ \mathit{fact}\ \{\mathit{Post}\}$ \\
\lean{pre} &
  $\{?P_0\}\ \mathit{fact}\ \{\mathit{Post}\}$, and the obligation $\ldots \Rightarrow \sigma \in {?P_0}$ \\
\lean{assign_seq} ($f := 1$) &
  $\{?P_1\}\ i := 1\,;\,\mathtt{while}\ldots\ \{\mathit{Post}\}$, with $?P_0 = \{\sigma \mid \sigma[f \mapsto 1] \in {?P_1}\}$ \\
\lean{assign_seq} ($i := 1$) &
  $\{?P_2\}\ \mathtt{while}\ (i \le n)\ldots\ \{\mathit{Post}\}$: substitutions pile up around an unknown \\
\lean{while} ($I$) &
  fixes $?P_2 := I$; three goals: the start $\ldots \Rightarrow \sigma[f \mapsto 1][i \mapsto 1] \in I$, the body $\{I \wedge i \le n\}\ldots\{I\}$, the exit \\
\lean{assign_seq}, \lean{simp}, \lean{omega} &
  the three goals close, as in \textsc{wp} \\
\end{tabular}
\caption{An interactive proof of factorial in \textsc{wp} and in \textsc{hoare}. Each row
is a proof step: the left column names the step that the agent performs, after the
tactic or the rule that it uses, and the right column gives the goal that it leaves. $\sigma_0$ is the initial state, $\mathit{Post}$ the
postcondition, $\sigma \in \WP\llbracket c\rrbracket\,Q$ says that $c$, run from
$\sigma$, is safe and ends in $Q$, and $?P_i$ is an assertion not yet known, that a
later step fixes. In \textsc{wp} the state stays concrete and only the invariant $I$
is written by hand; in \textsc{hoare} the substitutions pile up around an unknown
assertion until the \lean{while} step fixes it.}
\label{fig:fact}
\end{figure}

\subsection{\hsc{vcgen}: proving the conditions computed by a generator}

In \textsc{vcgen}, the agent writes annotations and a generator inside Lean
computes the verification conditions, which the agent then proves. The
annotations are a loop invariant at every \texttt{while}, an optional cut
assertion at every join of a conditional, and the procedure contracts. The
language itself has no annotation syntax: an annotated command is a separate
definition, with an erasure back to the command, checked by the kernel.

The conditions are computed in a nested form, in which the rest of the body is a
continuation $K$, a predicate on states, so that each fact is stated once and
nothing is copied. For a command $c$, a state $\sigma$ and a continuation $K$,
$\mathsf{vc}(c, \sigma, K)$ is defined by recursion on $c$, with
$R$ the assertion on returns, a predicate on exits:
{\small
\[
\begin{array}{r@{\ }c@{\ }l}
\mathsf{vc}(\kw{skip}, \sigma, K) &=& K(\sigma) \\
\mathsf{vc}(\kw{return}, \sigma, K) &=& R(\retn\ \bot\ \sigma) \\
\mathsf{vc}(\kw{return}\ e, \sigma, K) &=& \mathsf{def}(e,\sigma) \wedge R(\retn\ \mathsf{val}(e,\sigma)\ \sigma) \\
\mathsf{vc}(\kw{assert}\ b, \sigma, K) &=& \mathsf{def}(b,\sigma) \wedge b(\sigma) \wedge K(\sigma) \\
\mathsf{vc}(\kw{assume}\ b, \sigma, K) &=& \mathsf{def}(b,\sigma) \wedge (b(\sigma) \Rightarrow K(\sigma)) \\
\mathsf{vc}(x := e, \sigma, K) &=& \mathsf{def}(e,\sigma) \wedge
  K(\sigma[x \mapsto \mathsf{val}(e,\sigma)]) \\
\mathsf{vc}(c_1 ; c_2, \sigma, K) &=&
  \mathsf{vc}(c_1, \sigma, \lambda\sigma_1.\ \mathsf{vc}(c_2, \sigma_1, K)) \\
\mathsf{vc}(\kw{if}\ b\ \kw{then}\ c_1\ \kw{else}\ c_2, \sigma, K) &=&
  \mathsf{def}(b,\sigma) \wedge
  (b(\sigma) \Rightarrow \mathsf{vc}(c_1, \sigma, \mathsf{True})) \\
 && {}\wedge\ (\neg b(\sigma) \Rightarrow \mathsf{vc}(c_2, \sigma, \mathsf{True})) \\
 && {}\wedge\ \forall\sigma'.\ \bigl(b(\sigma) \wedge \mathsf{rel}(c_1, \sigma, \sigma')\bigr) \vee
  \bigl(\neg b(\sigma) \wedge \mathsf{rel}(c_2, \sigma, \sigma')\bigr) \\
 && \qquad\qquad \Rightarrow K(\sigma') \\
\mathsf{vc}(\kw{if}^{\varphi}\ b\ \kw{then}\ c_1\ \kw{else}\ c_2, \sigma, K) &=&
  \mathsf{def}(b,\sigma) \wedge
  \bigl(b(\sigma) \Rightarrow \mathsf{vc}(c_1, \sigma,
  \lambda\sigma'.\ \varphi(\sigma') \wedge \mathsf{fr}_{\kw{if}}(\sigma, \sigma'))\bigr) \\
 && {}\wedge\ \bigl(\neg b(\sigma) \Rightarrow \mathsf{vc}(c_2, \sigma,
  \lambda\sigma'.\ \varphi(\sigma') \wedge \mathsf{fr}_{\kw{if}}(\sigma, \sigma'))\bigr) \\
 && {}\wedge\ \forall\sigma'.\ \varphi(\sigma') \wedge \mathsf{fr}_{\kw{if}}(\sigma, \sigma')
  \Rightarrow K(\sigma') \\
\mathsf{vc}(\kw{while}_I\ b\ \kw{do}\ c, \sigma, K) &=&
  I(\sigma) \wedge \forall\sigma'.\ I(\sigma') \wedge \mathsf{fr}_c(\sigma, \sigma')
  \Rightarrow \mathsf{def}(b,\sigma') \\
 && \qquad {}\wedge\ \bigl(b(\sigma') \Rightarrow \mathsf{vc}(c, \sigma',
  \lambda\sigma''.\ I(\sigma'') \wedge \mathsf{fr}_c(\sigma, \sigma''))\bigr) \\
 && \qquad {}\wedge\ \bigl(\neg b(\sigma') \Rightarrow K(\sigma')\bigr)
\end{array}
\]}

where $\mathsf{def}(e, \sigma)$ says that $e$ evaluates without fault in $\sigma$,
$\mathsf{val}(e, \sigma)$ is its value, and $\mathsf{rel}(c, \sigma, \sigma')$ says that
$c$ runs $\sigma$ to $\sigma'$,
the state being a variable so that a conditional's branches carry no copy of an
incoming assertion. The body of a loop is checked in place, under the quantification
over the states that satisfy the invariant, so that the invariant is established on
entry, preserved by the body, and gives the rest of the program on exit. The
\emph{frame} $\mathsf{fr}_c(\sigma, \sigma')$ says that every global and every
local that $c$ does not write has the same value in $\sigma$ and $\sigma'$: it is
conjoined to the invariant, so that the invariant need not say so, as in Boogie,
Why3 and Dafny. An invariant may also mention the entry state of the body, which we
leave implicit. Stores, \texttt{havoc} and calls follow the same pattern as the
assignment, with the bounds, the quantification over the value and the contracts
respectively. A conditional may carry a cut $\varphi$
(the row $\kw{if}^{\varphi}$), with $\mathsf{fr}_{\kw{if}}$ the frame of the
conditional, that is, of the two branches together. The two branches are checked
against $\varphi$ and the conditions continue from $\varphi$ instead of the
disjunction of the branches. A cut plays for a conditional the role that an invariant
plays for a loop: the two branches must establish it, together with the frame, and the
rest of the program is checked from it, instead of being checked after the join of the
two branches, which would copy it along both paths. The conditions of a body $c$ from its entry
state $\tau$ with postcondition $Q$ are $\mathsf{vc}(c, \tau, Q)$, and the goal of a
\textsc{vcgen} task is that there are contracts and annotations under which every
procedure meets its contract and the entry body meets the specification, in this sense.
The generator is proved sound against the semantics.

\paragraph{Example.}
Take the factorial program of Figure~\ref{fig:fact}, annotated with the invariant
$I$:
\[
f := 1\,;\ i := 1\,;\ \kw{while}_I\ (i \le n)\ \kw{do}\ f := f \cdot i\,;\ i := i + 1
\]
The conditions $\mathsf{vc}(c, \tau, \mathit{Post})$ unfold
into three arithmetic goals (the frame is left out), one for the entry of the loop, one for the
preservation of the invariant by the body, and one for its exit:
\[
\begin{array}{l}
I(\tau[f, i \mapsto 1]) \quad\text{(given } 0 \le n\text{)} \\
\forall\sigma.\ I(\sigma) \wedge i \le n \Rightarrow
  I(\sigma[f \mapsto f \cdot i][i \mapsto i + 1]) \\
\forall\sigma.\ I(\sigma) \wedge i > n \Rightarrow \mathit{Post}(\tau, \sigma)
\end{array}
\]
that is, $1 \le n+1 \wedge 1 = 0!$; then $1 \le i+1 \le n+1 \wedge f \cdot i = i!$
under $I \wedge i \le n$; then $f = n!$ under $I \wedge i > n$. The agent writes the
invariant, and proves the three goals, which are the same as in the \textsc{wp}
proof.

\paragraph{Soundness and completeness.}
Each of the three logics comes with a theorem proved in Lean that its task
statement is equivalent to the semantic Hoare triple: a \textsc{hoare}, a
\textsc{wp} or a \textsc{vcgen} proof of a program gives
$\triple{\mathit{pre}}{\prog}{\mathit{post}}$ (soundness), and conversely a program that meets
its specification has such a proof, provided that the contracts and invariants
are supplied exactly (relative completeness), with no hypothesis of
well-formedness on the program. These assertions are what the agent has to find.
So the four positive goals express the same fact: the methods change what the agent is
handed and what its goal looks like, not what is true.

These theorems have a cost for the experiment. They would let the agent reduce a
goal in a logic to a goal on the semantics, and so turn all methods into
\textsc{opsem}. They are therefore withheld from the files given to the agent,
and the grader forbids importing them.

\section{Benchmarks}

The benchmarks, with their specifications, and the evaluation scripts are available
online\footnote{\url{https://github.com/facebookresearch/leanified-hoare-logic}}.

\paragraph{Textbook-83.}
83 hand-written programs (assignments, arrays, conditionals and loops, no
calls), with functional specifications, 23 of them with a specification that
does not hold (negative instances) and 60 with one that holds. They range from
a few statements to a few dozen, and are small enough for a close reading of
what the agent does. The largest, such as the iterative quicksort of
Figure~\ref{fig:quicksort}, are about 35 lines long once written in C.
Tables~\ref{tab:textbook} and~\ref{tab:textbook2} list them by specification,
with their family and their size. The specification is the postcondition on the
final state, given in words; the preconditions, such as the length of an array held
in a variable \lean{n} or a divisor different from zero, are left out, and a
program that reads an array also states that it leaves it unchanged. The size
(LoC) estimates the lines that the program would have in C, computed from the
\LHL{} program: one line per simple command, one for the header of a loop or of a
conditional, one closing brace for a loop, and for a conditional the line
\texttt{\} else \{} and a closing brace.

\begin{table}[!tbp]
\centering
\footnotesize
\begin{tabular}{@{}p{1.3cm}p{3.9cm}p{0.9cm}p{0.42\linewidth}@{}}
\toprule
Family & Programs & LoC & Specification \\
\midrule
Straight & \lean{absVal} & 5 & $r = |x|$ \\
 & \lean{clamp} & 7 & $\mathit{lo} \le r \le \mathit{hi}$, and $r = x$ when $x$ is already in $[\mathit{lo}, \mathit{hi}]$ \\
 & \lean{divSafe} & 5 & $q = x / y$, and $q = 0$ when $y = 0$ \\
 & \lean{firstTwoSum} & 1 & $s = a[0] + a[1]$ \\
 & \lean{horner3} & 1 & $r = c_2 x^2 + c_1 x + c_0$ \\
 & \lean{matElem} & 1 & $v$ is the cell $(i, j)$ of the row-major $r \times c$ matrix $a$ \\
 & \lean{max3} & 7 & $m$ is the largest of $x, y, z$ \\
 & \lean{median3} & 19 & $m$ is the median of $x, y, z$ \\
 & \lean{signOf} & 9 & $s$ is the sign of $x$: $-1$, $0$ or $1$ \\
 & \lean{swapIdx} & 3 & $a$ with the cells $i$ and $j$ exchanged, the others unchanged \\
\midrule
Arith & \lean{collatz} & 10 & the Collatz iteration from $n$ under a budget of steps: it stops at $v = 1$ or after $\mathit{budget}$ steps \\
 & \lean{digitSum} & 6 & $s$ is the sum of the decimal digits of $n$ \\
 & \lean{divMod} & 6 & $q \cdot y + r = x$ and $0 \le r < y$ \\
 & \lean{extGcd} & 19 & $g = \gcd(x, y)$ and $s_a x + t_a y = g$ (Bézout) \\
 & \lean{factorial} & 6 & $f = n!$ \\
 & \lean{fibIter} & 9 & $p = F(n-1)$ and $c = F(n)$ \\
 & \lean{gcdSub} & 10 & $g = \gcd(x, y)$ \\
 & \lean{isPrime} & 10 & $p = 1$ iff $n$ is prime, and otherwise $w$ is a divisor of $n$ with $1 < w < n$ \\
 & \lean{isqrt} & 4 & $r^2 \le n < (r+1)^2$ \\
 & \lean{powFast} & 10 & $r = b^e$ \\
\midrule
Loops & \lean{countUpDown} & 6 & $y = n$ and $x = 0$ \\
 & \lean{gaussSum} & 6 & $2s = n(n+1)$ \\
 & \lean{mulByAdd} & 6 & $\mathit{acc} = a \cdot b$ \\
 & \lean{nestedCount} & 10 & $c = n \cdot m$ \\
 & \lean{oddSquares} & 6 & $s = n^2$ \\
 & \lean{parityLoop} & 11 & $e = \lceil n/2 \rceil$ and $o = \lfloor n/2 \rfloor$ \\
 & \lean{sum01} & 6 & $\mathit{sn} = 2n$ \\
 & \lean{twoSpeeds} & 6 & $y = 3n$ \\
 & \lean{upThenDown} & 8 & $\mathit{mid} = n$ and $x = 0$ \\
\bottomrule
\end{tabular}
\caption{The 83 programs of Textbook-83, one row per specification: straight-line, arithmetic and loop programs. Some programs come with a variant with a bug, which has the same specification and is not listed apart. LoC is the estimated number of lines of the program written in C (see the text), the largest of the row; the last column gives the postcondition in words.}
\label{tab:textbook}
\end{table}

\begin{table}[!tbp]
\centering
\footnotesize
\begin{tabular}{@{}p{1.3cm}p{3.9cm}p{0.9cm}p{0.42\linewidth}@{}}
\toprule
Family & Programs & LoC & Specification \\
\midrule
Arrays & \lean{arrayMax} & 8 & $m$ is a maximum of $a[0..n)$, and $a$ is unchanged \\
 & \lean{arrayMin} & 8 & $m$ is a minimum of $a[0..n)$, and $a$ is unchanged \\
 & \lean{arraySum} & 6 & $s$ is the sum of $a[0..n)$ \\
 & \lean{average} & 8 & integer average of $a[0..n)$: $m \cdot n + r = \sum a$ and $0 \le r < n$ \\
 & \lean{bucketize} & 11 & for $j < b$, $c[j]$ counts the entries of $a$ congruent to $j$ modulo $b$ \\
 & \lean{dedupSorted} & 10 & $b[0..m)$ is the sorted array $a$ without its adjacent duplicates \\
 & \lean{dutchFlag} & 21 & $a$, with values in $\{0, 1, 2\}$, ends sorted and is a permutation of its initial contents \\
 & \lean{kadane} & 14 & $\mathit{best}$ is the largest sum of a non-empty contiguous subarray of $a$ \\
 & \lean{linearSearch} & 8 & $\mathit{idx}$ is the first index holding $\mathit{key}$, or $-1$ if there is none \\
 & \lean{majority} & 16 & $\mathit{cand}$ is the element that occurs more than $n/2$ times, if there is one \\
 & \lean{meanPositive} & 11 & $m$ is the integer mean of the strictly positive entries of $a$ \\
 & \lean{prefixSums} & 6 & $p[i] = a[0] + \dots + a[i]$ for every $i < n$ \\
 & \lean{reverseArr} & 5 & $b$ is $a$ reversed \\
 & \lean{reverseInPlace} & 9 & $a$ is reversed in place \\
 & \lean{rotateLeft} & 6 & $b$ is $a$ rotated left by $k$ \\
 & \lean{sieve} & 18 & $\mathit{isP}[i] = 1$ iff $i$ is prime, for every $i < n$ \\
\midrule
Search & \lean{binarySearch} & 15 & on a sorted array, $\mathit{idx}$ is an index holding $\mathit{key}$, or $-1$ if there is none \\
 & \lean{kmpFailure} & 13 & $f[i]$ is the length of the longest proper border of the prefix $p[0..i]$ (failure table of Knuth--Morris--Pratt) \\
 & \lean{matMul} & 15 & $c = a \cdot b$ for $n \times n$ row-major matrices \\
 & \lean{naiveMatch} & 18 & $\mathit{at}$ is the first index where $p$ occurs in $t$, or $-1$ if it does not occur \\
 & \lean{runLength} & 12 & $\mathit{val}[0..m)$ and $\mathit{len}[0..m)$ encode $a$ by runs: expanding them gives $a$, every length is positive, and two consecutive values differ \\
 & \lean{transpose} & 9 & $b$ is the transpose of the $r \times c$ matrix $a$ \\
 & \lean{twoSumSorted} & 15 & on a sorted array, $\mathit{found} = 1$ with $\mathit{lo} < \mathit{hi}$ and $a[\mathit{lo}] + a[\mathit{hi}] = \mathit{target}$, or $\mathit{found} = 0$ and no pair sums to $\mathit{target}$ \\
\midrule
Sorting & \lean{binaryInsertionSort}, \lean{bubbleSort}, \lean{gnomeSort}, \lean{heapSort}, \lean{insertionSort}, \lean{mergeSortBU}, \lean{quickSortIter}, \lean{selectionSort} & 41 & $a$ is sorted, and is a permutation of its initial contents \\
\bottomrule
\end{tabular}
\caption{The programs of Textbook-83 (continued): arrays, search and sorting. The sorting algorithms share one specification.}
\label{tab:textbook2}
\end{table}

\paragraph{SVD-100.}
100 C programs from SV-COMP~\citep{svcomp}, translated automatically into \LHL{} by a
translator that maps C commands to \LHL{} commands, in seven categories
(Table~\ref{tab:svd}). They are taken from the programs of the
sv-benchmarks suite with a permissive licence, in turn from each directory of a
category, so as to spread the sizes, with at most one of two twin programs unless
their verdicts differ, and at most 30\,\% of refutations. The property is
unreachability of an error call, so the agent proves that error paths are
infeasible or exhibits a feasible one: in SV-COMP's labels, 80 programs satisfy
the property (positive instances) and 20 violate it (negative ones). The programs
are larger than the textbook ones. The translation is not faithful to C: it ignores casts and does not wrap arithmetic.
This is enough for a benchmark that needs a good diversity of programs and of positive
and negative instances.

\begin{table}[!tbp]
\centering
\footnotesize
\begin{tabular}{@{}lp{0.52\linewidth}rr@{}}
\toprule
Category & What the programs do & Programs & Size \\
 & & & {\scriptsize lines of C} \\
\midrule
Loops & Small programs built around loops, some of them nested, whose proof needs an invariant. & 23 & 21 \\
Arrays & Initialising, copying, comparing, reversing and sorting arrays. & 23 & 28 \\
Recursive & Recursive functions: Ackermann, Fibonacci, McCarthy 91, gcd, towers of Hanoi. & 19 & 24 \\
ControlFlow & Chains of conditional branches, and interpolation computations. & 13 & 18 \\
BitVectors & Bit-level arithmetic: gcd, parity, modulus, conversions. & 11 & 20 \\
ECA & Large generated state machines of event-condition-action rules. & 6 & 1018 \\
XCSP & Puzzles of constraint programming (such as all-interval series), encoded as programs. & 5 & 1979 \\
\bottomrule
\end{tabular}
\caption{The seven categories of SVD-100: the number of programs and their mean size, in
estimated lines of C, computed from the \LHL{} program as for Textbook-83.}
\label{tab:svd}
\end{table}

\paragraph{CLIB-106.}
106 tasks: one per procedure of five real C libraries (100 in all), plus one per \emph{driver} (6 in all). A driver is a
\texttt{main} program that uses a library as a C client would, for instance by
encoding then decoding a byte string, and its specification is the claim of the
library.
The libraries are anonymised here and named A to E by decreasing number of tasks
(Table~\ref{tab:clib}). Each library is transcribed,
function by function, into \LHL{}. The memory is one flat array of cells, pointers
are integer offsets into it, and cell zero is the null pointer. Dynamic allocation
is a bump allocator over this array: \texttt{malloc} hands out the next free cells,
and returns null when the arena is exhausted, as C does; \texttt{free} releases
nothing; a local object whose address is taken is allocated in the same arena at
the call and released on return. A library comes with a claim about the whole
library (Table~\ref{tab:clib}). We keep only positive
instances, to focus on harder tasks than the other families: richer specifications than
in SVD-100, and bigger programs than in Textbook-83.

\begin{table}[!tbp]
\centering
\footnotesize
\begin{tabular}{@{}lp{0.52\linewidth}rr@{}}
\toprule
 & What it does, and the claim & Tasks & Size \\
 & & {\scriptsize procedures + drivers} & {\scriptsize lines of C} \\
\midrule
A & A compression library. Compressing then decompressing gives back the input. & 39 + 1 & 15 \\
B & Sorted lists of identifiers of a key-value store. Its functions sort, search and merge as specified. & 20 + 1 & 16 \\
C & A decompressor. No input makes it fault, and its output is that of an independent decoder. & 19 + 1 & 24 \\
D & The hexadecimal and base64 encodings of a cryptographic library. Encoding then decoding gives back the input. & 14 + 1 & 21 \\
E & The address conversions of a network stack, for the two versions of the protocol. Printing an address then parsing it gives back the address. & 8 + 2 & 58 \\
\bottomrule
\end{tabular}
\caption{The five libraries of CLIB-106: the number of tasks (procedures and drivers) and
the mean size of a procedure, in estimated lines of C, computed from the \LHL{} program as
for Textbook-83.}
\label{tab:clib}
\end{table}

The claim of a library is proved from a \emph{contract table}, which gives each
procedure a contract, a predicate on the states before and after a call, written
without the semantics. A task fixes the table and asks for the proof of one
procedure against its contract or, for a driver, the claim of the library from the
contracts of its procedures. This keeps the proofs compositional, one function at a
time, and leaves out the orchestration of these proofs into the proof of the whole
program, which is orthogonal to the proof methods that we compare: we check this
assembly with tests, and it is not a task. For \textsc{opsem}, the contracts of the direct callees of a procedure
$f$ are hypotheses,
\[
\mathit{ProcHolds}\,c_{g_1}\,T\,g_1\to\cdots\to\mathit{ProcHolds}\,c_{g_N}\,T\,g_N\to
\mathit{ProcHolds}\,c_f\,T\,f,
\]
which an inversion of the big-step judgment at a call uses. For the three other
methods, the goal is a derivation of the body under the fixed table, and there are
no hypotheses: the call rule reads the contracts of the callees in the table.

\section{Evaluation}\label{sec:eval}

\subsection{Experimental setting}

\paragraph{Agent and model.}
An agent receives one task: the file of Section~\ref{sec:methods} with the
theorem to prove, the \LHL{} library compiled, and the checker, which compiles the
file with Lean and returns its diagnostics. It iterates (submit, read the diagnostics,
fix) within a budget of checker calls, and returns a file. The method is the only
thing that varies between the four arms of a benchmark, and it changes the goal, the
files that the task imports and the instructions; the model, the tools and the budget
are the same.
The model is Muse Wonder, with one sample per task and method. The experiments on the three families run in
\texttt{lhl-harness}, the minimal harness that we release with the project,
whose tools read, write and edit files in the agent's workspace, run shell commands in
a sandbox with no network and no Lean toolchain, and call the checker, the only way
to run Lean. An attempt
ends when the agent submits its file, spends its budget of Lean checker calls, or
reaches its limit of turns or of active time (Table~\ref{tab:protocol}); the
conversation is never compacted.

\paragraph{Measures.}
We measure proof easiness with several sensors, per attempt and per method.
\emph{Success}: the share of attempts whose final file the grader accepts,
within a fixed budget of checker calls. We count every attempt: one that ends
without a verdict (the model service fails, Lean times out at the grade, the
comparator crashes) counts as a failure, since otherwise a method whose long
attempts fail more often looks better. \emph{Speed}: how many checker calls, how
many seconds or how many tokens a successful attempt needs, as the share of tasks
solved within each budget. \emph{Agent cost}: the tokens spent, uncached input plus
output, over the whole attempt, failed checks included. \emph{Lean cost}: the
heartbeats of the final proof, a deterministic count of the work Lean does to check
it (in units of \texttt{maxHeartbeats}, the raw count over 1\,000), which does not
depend on the load of the machine, and the ratio of the time that an attempt spends
in Lean to the time that it spends waiting for the model. To compare two methods
fairly on cost, we compare them task by task, on the tasks that all four solve:
an unsolved task costs the budget and not the method. Each benchmark is presented in the
same way: the share of tasks solved within $k$ checks, $t$ seconds and $T$ tokens, then
the costs on the tasks that the four methods solve, grouped as in
Table~\ref{tab:protocol}.

\paragraph{Relation to pass@$k$ and refine@$k$.}
Our protocol is of the refine@$k$ kind, not of the pass@$k$ kind. Pass@$k$ draws $k$
independent attempts and counts a success if one of them passes; each attempt is
checked once, at its end. In refine@$k$, a single attempt iterates: after each Lean check the
agent reads the diagnostics and repairs its file, up to $k$ checks. We draw one
sample per task and method, so that there is no pass@$k$ over several samples, and the
budget $k$ is the number of Lean checker calls. An attempt is also bounded, separately, in
turns and in time (Table~\ref{tab:protocol}). A turn is a response of the model, which may call a tool to read,
write or edit a file, to run a command or to check; only the Lean checks count in
$k$. An attempt ends at the first of its limits. The agent is told its budget of
checks, but not its limits of turns and time. The curves of success within $k$ calls
are rebuilt from a run at the largest budget, as the attempts that passed with at most
$k$ checks; they assume that the agent would behave the same way if it were told
a smaller budget.

\paragraph{Protocols.}
The three benchmarks are run in the same way, with the limits of
Table~\ref{tab:protocol}. The tasks of CLIB-106 are harder, so its limits of turns and of
time are looser. Its run allowed 100 checker calls; we analyse the first 50, because
the implementation of \textsc{vcgen} seems to suffer from inefficiencies beyond, with
many timeouts, so that the comparison would measure them more than the method. We keep
longer experiments for later. An attempt counts as a pass on CLIB-106 only if it passes
within 50 calls.

\begin{table}[!tbp]
\centering
\footnotesize
\setlength{\tabcolsep}{4pt}
\begin{tabular}{@{}lrrrrlr@{}}
\toprule
Benchmark & Tasks & Pos. / neg. & Checks & Turns / time & Costs grouped by & Solved by all four \\
\midrule
Textbook-83 & 83 & 60 / 23 & 25 & 120 / 900\,s & program size & 72 \\
SVD-100 & 100 & 80 / 20 & 25 & 120 / 900\,s & SV-COMP category & 73 \\
CLIB-106 & 106 & 106 / 0 & 50 & 400 / 5400\,s & library & 55 \\
\bottomrule
\end{tabular}
\caption{The protocol of the three benchmarks: number of tasks (one attempt per task and
method), limits of an attempt (Lean checks, turns and active time), grouping of the
costs, and number of tasks solved by the four methods, on which the costs are compared.
On CLIB-106, the run allowed 100 checks and we analyse the first 50.}
\label{tab:protocol}
\end{table}

\subsection{Results}

\paragraph{Success on Textbook-83.}
The 23 negative programs, whose specification does not hold, are refuted by running the
program, which is the same in the four methods, and every method solves all 23: they lift
every curve by 27.7 points. The methods differ on the 60 positive programs.
Figure~\ref{fig:cdf} gives the share of the 83 programs solved within $k$ checks,
within $t$ seconds and within $T$ tokens. At the full budget of 25 calls,
\textsc{vcgen} solves 96.4\,\% of the programs (80), \textsc{hoare} 95.2\,\%,
\textsc{wp} 94.0\,\% and \textsc{opsem} 89.2\,\% (74), that is 95, 93, 92 and 85\,\%
of the 60 positive programs. At a budget of 5 calls, \textsc{vcgen} solves 80.7\,\%,
\textsc{hoare} and \textsc{wp} 62.7\,\% and \textsc{opsem} 57.8\,\%; at 11 calls, 95.2,
83.1, 86.7 and 71.1\,\%. The 21 attempts that do not pass are all on positive programs
(17 failures and 4 submissions that the grader flags as cheats), and no method solves
mergeSortBU. The curves in time and in tokens have the same shape: at 100 seconds
\textsc{vcgen} has solved 60\,\% of the programs, against 41 to 53\,\%, and at 100k
tokens 76\,\%, against 57 to 71\,\%.

\begin{figure}[p]
\centering
\begin{subfigure}{\linewidth}
\centering
\begin{tikzpicture}
\begin{axis}[width=0.95\linewidth, height=0.38\linewidth,
  ymin=-3, ymax=100, ytick={0,25,50,75,100}, ymajorgrids, xmajorgrids,
  grid style={draw=gray!30}, tick label style={font=\scriptsize},
  ylabel={programs solved (\%)},
  every axis plot/.append style={thick, const plot},
  legend style={at={(0.97,0.03)}, anchor=south east, font=\scriptsize, draw=none,
    fill=white, fill opacity=0.8, text opacity=1},
  legend image post style={thick}, xmin=0, xmax=25, xtick={0,5,10,15,20,25},
  xlabel={checker calls $k$}]
\addplot[color=cOpsem] table[col sep=comma, x=x, y=opsem] {data/textbook-checks-cdf.csv};
\addplot[color=cHoare] table[col sep=comma, x=x, y=hoare] {data/textbook-checks-cdf.csv};
\addplot[color=cWp] table[col sep=comma, x=x, y=wp] {data/textbook-checks-cdf.csv};
\addplot[color=cVcgen] table[col sep=comma, x=x, y=vcgen] {data/textbook-checks-cdf.csv};
\legend{\textsc{opsem}, \textsc{hoare}, \textsc{wp}, \textsc{vcgen}}
\end{axis}
\end{tikzpicture}
\caption{within $k$ checker calls, rebuilt from the run at 25 calls.}
\label{fig:cdfchecks}
\end{subfigure}
\medskip
\begin{subfigure}{\linewidth}
\centering
\begin{tikzpicture}
\begin{axis}[width=0.95\linewidth, height=0.38\linewidth,
  xmode=log, ymin=-3, ymax=100, ytick={0,25,50,75,100}, ymajorgrids, xmajorgrids,
  grid style={draw=gray!30}, tick label style={font=\scriptsize},
  ylabel={programs solved (\%)},
  every axis plot/.append style={thick, const plot},
  legend style={at={(0.97,0.03)}, anchor=south east, font=\scriptsize, draw=none,
    fill=white, fill opacity=0.8, text opacity=1},
  legend image post style={thick}, xmin=10, xmax=4000, xtick={10,100,1000}, xticklabels={10\,s,100\,s,1000\,s},
  xlabel={time $t$ of the attempt}]
\addplot[color=cOpsem] table[col sep=comma, x=x, y=opsem] {data/textbook-time-cdf.csv};
\addplot[color=cHoare] table[col sep=comma, x=x, y=hoare] {data/textbook-time-cdf.csv};
\addplot[color=cWp] table[col sep=comma, x=x, y=wp] {data/textbook-time-cdf.csv};
\addplot[color=cVcgen] table[col sep=comma, x=x, y=vcgen] {data/textbook-time-cdf.csv};
\legend{\textsc{opsem}, \textsc{hoare}, \textsc{wp}, \textsc{vcgen}}
\end{axis}
\end{tikzpicture}
\caption{within $t$ seconds of the whole attempt (logarithmic axis).}
\label{fig:cdftime}
\end{subfigure}
\medskip
\begin{subfigure}{\linewidth}
\centering
\begin{tikzpicture}
\begin{axis}[width=0.95\linewidth, height=0.38\linewidth,
  xmode=log, ymin=-3, ymax=100, ytick={0,25,50,75,100}, ymajorgrids, xmajorgrids,
  grid style={draw=gray!30}, tick label style={font=\scriptsize},
  ylabel={programs solved (\%)},
  every axis plot/.append style={thick, const plot},
  legend style={at={(0.97,0.03)}, anchor=south east, font=\scriptsize, draw=none,
    fill=white, fill opacity=0.8, text opacity=1},
  legend image post style={thick}, xmin=3000, xmax=3000000, xtick={10000,100000,1000000}, xticklabels={10k,100k,1M},
  xlabel={tokens $T$ spent by the attempt}]
\addplot[color=cOpsem] table[col sep=comma, x=x, y=opsem] {data/textbook-tokens-cdf.csv};
\addplot[color=cHoare] table[col sep=comma, x=x, y=hoare] {data/textbook-tokens-cdf.csv};
\addplot[color=cWp] table[col sep=comma, x=x, y=wp] {data/textbook-tokens-cdf.csv};
\addplot[color=cVcgen] table[col sep=comma, x=x, y=vcgen] {data/textbook-tokens-cdf.csv};
\legend{\textsc{opsem}, \textsc{hoare}, \textsc{wp}, \textsc{vcgen}}
\end{axis}
\end{tikzpicture}
\caption{within $T$ tokens, uncached input plus output (logarithmic axis).}
\label{fig:cdftokens}
\end{subfigure}
\caption{Share of the 83 programs of Textbook-83 solved, by method.}
\label{fig:cdf}
\end{figure}

\paragraph{Cost on Textbook-83.}
The costs are compared on the 72 programs that the four methods all solve; the 11 others
are positive programs, among the array, search and sorting programs, that at least one
method fails. Figure~\ref{fig:cost-textbook} groups them by size, in estimated lines of C.
On the largest programs, the mean cost is 181k tokens for \textsc{opsem}, 158k for
\textsc{wp}, 109k for \textsc{hoare} and 101k for \textsc{vcgen}. On the largest programs, the median heartbeats of the final proof are
34k for \textsc{vcgen}, against 12k to 13k for the other methods, and the ratio of the
Lean time to the model time is 0.33 for \textsc{vcgen}, against 0.09 to 0.17.

\newcommand{\sizebars}[3]{%
\begin{tikzpicture}
\begin{axis}[ybar, width=0.95\linewidth, height=0.3\linewidth,
  bar width=7pt, #2, ylabel={#3}, xlabel={program size (lines of C code)},
  xtick={1,2,3,4},
  xticklabels={\shortstack{1--5\\{\scriptsize $n{=}13$}},
    \shortstack{6--8\\{\scriptsize $n{=}24$}},
    \shortstack{9--12\\{\scriptsize $n{=}22$}},
    \shortstack{13+\\{\scriptsize $n{=}13$}}},
  enlarge x limits=0.1, tick label style={font=\scriptsize},
  ymajorgrids, grid style={draw=gray!30},
  legend style={at={(0.02,0.98)}, anchor=north west, font=\scriptsize,
    legend columns=4, draw=none}]
\addplot[draw=cOpsem, fill=cOpsem!60] table[col sep=comma, x=bin, y=opsem] {#1};
\addplot[draw=cHoare, fill=cHoare!60] table[col sep=comma, x=bin, y=hoare] {#1};
\addplot[draw=cWp, fill=cWp!60] table[col sep=comma, x=bin, y=wp] {#1};
\addplot[draw=cVcgen, fill=cVcgen!60] table[col sep=comma, x=bin, y=vcgen] {#1};
\legend{\textsc{opsem}, \textsc{hoare}, \textsc{wp}, \textsc{vcgen}}
\end{axis}
\end{tikzpicture}}

\begin{figure}[p]
\centering
\begin{subfigure}{\linewidth}
\centering
\sizebars{data/textbook-tokens-by-size.csv}{ymode=log, ymin=10, ymax=300,
  ytick={10,100}, yticklabels={10k,100k}}{tokens per program}
\caption{Mean number of tokens per program (uncached input plus output), on a log scale.}
\label{fig:tokens}
\end{subfigure}
\medskip
\begin{subfigure}{\linewidth}
\centering
\sizebars{data/textbook-heartbeats-by-size.csv}{ymode=log, ymin=300, ymax=100000,
  ytick={1000,10000,100000}, yticklabels={1k,10k,100k}}{heartbeats of the final proof}
\caption{Median heartbeats of the final proof, on a log scale.}
\label{fig:heartbeats}
\end{subfigure}
\medskip
\begin{subfigure}{\linewidth}
\centering
\sizebars{data/textbook-leanratio-by-size.csv}{ymin=0, ymax=0.5, ytick={0,0.1,0.2,0.3,0.4,0.5}}{Lean time / model time}
\caption{Ratio of the Lean time of all the checks to the time spent in the requests to the model, both summed over the programs of the group.}
\label{fig:leanratio}
\end{subfigure}
\caption{Cost on Textbook-83, by program size in estimated lines of C code: for each group of programs and each method, over the programs that all four methods solve. $n$ is the number of programs in the group, 72 in all.}
\label{fig:cost-textbook}
\end{figure}

\paragraph{Success on SVD-100.}
Figure~\ref{fig:svdcdf} gives the share of the 100 programs
solved within $k$ checks, within $t$ seconds and within $T$ tokens. At the full budget of
25 calls, \textsc{wp} solves 90.0\,\% of the programs, \textsc{hoare} 89.0\,\%,
\textsc{vcgen} 85.0\,\% and \textsc{opsem} 78.0\,\%; at a budget of 11 calls,
\textsc{hoare} and \textsc{vcgen} 76.0\,\%, \textsc{wp} 74.0\,\% and \textsc{opsem}
56.0\,\%. At 100 seconds \textsc{vcgen} has solved 50\,\% of the programs, against 18
to 41\,\%, and at 100k tokens 50\,\%, against 17 to 44\,\%.

\begin{figure}[p]
\centering
\begin{subfigure}{\linewidth}
\centering
\begin{tikzpicture}
\begin{axis}[width=0.95\linewidth, height=0.38\linewidth,
  ymin=-3, ymax=100, ytick={0,25,50,75,100}, ymajorgrids, xmajorgrids,
  grid style={draw=gray!30}, tick label style={font=\scriptsize},
  ylabel={programs solved (\%)},
  every axis plot/.append style={thick, const plot},
  legend style={at={(0.97,0.03)}, anchor=south east, font=\scriptsize, draw=none,
    fill=white, fill opacity=0.8, text opacity=1},
  legend image post style={thick}, xmin=0, xmax=25, xtick={0,5,10,15,20,25},
  xlabel={checker calls $k$}]
\addplot[color=cOpsem] table[col sep=comma, x=x, y=opsem] {data/svd-checks-cdf.csv};
\addplot[color=cHoare] table[col sep=comma, x=x, y=hoare] {data/svd-checks-cdf.csv};
\addplot[color=cWp] table[col sep=comma, x=x, y=wp] {data/svd-checks-cdf.csv};
\addplot[color=cVcgen] table[col sep=comma, x=x, y=vcgen] {data/svd-checks-cdf.csv};
\legend{\textsc{opsem}, \textsc{hoare}, \textsc{wp}, \textsc{vcgen}}
\end{axis}
\end{tikzpicture}
\caption{within $k$ checker calls, rebuilt from the run at 25 calls.}
\label{fig:svdchecks}
\end{subfigure}
\medskip
\begin{subfigure}{\linewidth}
\centering
\begin{tikzpicture}
\begin{axis}[width=0.95\linewidth, height=0.38\linewidth,
  xmode=log, ymin=-3, ymax=100, ytick={0,25,50,75,100}, ymajorgrids, xmajorgrids,
  grid style={draw=gray!30}, tick label style={font=\scriptsize},
  ylabel={programs solved (\%)},
  every axis plot/.append style={thick, const plot},
  legend style={at={(0.97,0.03)}, anchor=south east, font=\scriptsize, draw=none,
    fill=white, fill opacity=0.8, text opacity=1},
  legend image post style={thick}, xmin=10, xmax=4000, xtick={10,100,1000},
  xticklabels={10\,s,100\,s,1000\,s}, xlabel={time $t$ of the attempt}]
\addplot[color=cOpsem] table[col sep=comma, x=x, y=opsem] {data/svd-time-cdf.csv};
\addplot[color=cHoare] table[col sep=comma, x=x, y=hoare] {data/svd-time-cdf.csv};
\addplot[color=cWp] table[col sep=comma, x=x, y=wp] {data/svd-time-cdf.csv};
\addplot[color=cVcgen] table[col sep=comma, x=x, y=vcgen] {data/svd-time-cdf.csv};
\legend{\textsc{opsem}, \textsc{hoare}, \textsc{wp}, \textsc{vcgen}}
\end{axis}
\end{tikzpicture}
\caption{within $t$ seconds of the whole attempt (logarithmic axis).}
\label{fig:svdtime}
\end{subfigure}
\medskip
\begin{subfigure}{\linewidth}
\centering
\begin{tikzpicture}
\begin{axis}[width=0.95\linewidth, height=0.38\linewidth,
  xmode=log, ymin=-3, ymax=100, ytick={0,25,50,75,100}, ymajorgrids, xmajorgrids,
  grid style={draw=gray!30}, tick label style={font=\scriptsize},
  ylabel={programs solved (\%)},
  every axis plot/.append style={thick, const plot},
  legend style={at={(0.97,0.03)}, anchor=south east, font=\scriptsize, draw=none,
    fill=white, fill opacity=0.8, text opacity=1},
  legend image post style={thick}, xmin=3000, xmax=3000000,
  xtick={10000,100000,1000000}, xticklabels={10k,100k,1M},
  xlabel={tokens $T$ spent by the attempt}]
\addplot[color=cOpsem] table[col sep=comma, x=x, y=opsem] {data/svd-tokens-cdf.csv};
\addplot[color=cHoare] table[col sep=comma, x=x, y=hoare] {data/svd-tokens-cdf.csv};
\addplot[color=cWp] table[col sep=comma, x=x, y=wp] {data/svd-tokens-cdf.csv};
\addplot[color=cVcgen] table[col sep=comma, x=x, y=vcgen] {data/svd-tokens-cdf.csv};
\legend{\textsc{opsem}, \textsc{hoare}, \textsc{wp}, \textsc{vcgen}}
\end{axis}
\end{tikzpicture}
\caption{within $T$ tokens, uncached input plus output (logarithmic axis).}
\label{fig:svdtokens}
\end{subfigure}
\caption{Share of the 100 SVD programs solved, by method. An attempt with no verdict counts as a failure.}
\label{fig:svdcdf}
\end{figure}

\paragraph{Cost on SVD-100.}
The costs are compared on the 73 programs that the four methods all solve, grouped by
SV-COMP category (Figure~\ref{fig:cost-svd}). The categories are very uneven: Loops has
21 programs, Arrays 13, Recursive 17, ControlFlow 13, BitVectors 7, XCSP 1 and ECA 1, so
the last three only give an indication. On the four categories with at least 13
programs, \textsc{hoare} or \textsc{vcgen} is the cheapest in tokens and \textsc{opsem}
the dearest; in Arrays, \textsc{opsem} spends 236k tokens on average against 121k for
\textsc{vcgen}. The \textsc{vcgen} proofs have
the most heartbeats in Arrays, Recursive and ControlFlow (26k in Arrays, against 16k to
19k for the other methods), and the highest ratio of the Lean time to the model time in
each of the four large categories.

\newcommand{\familybars}[3]{%
\begin{tikzpicture}
\begin{axis}[ybar, width=0.95\linewidth, height=0.32\linewidth,
  bar width=4pt, #2, ylabel={#3},
  xtick={1,2,3,4,5,6,7},
  xticklabels={\shortstack{Loops\\{\tiny $n{=}21$}},
    \shortstack{Arrays\\{\tiny $n{=}13$}},
    \shortstack{Recursive\\{\tiny $n{=}17$}},
    \shortstack{Control-\\Flow\\{\tiny $n{=}13$}},
    \shortstack{Bit-\\Vectors\\{\tiny $n{=}7$}},
    \shortstack{ECA\\{\tiny $n{=}1$}},
    \shortstack{XCSP\\{\tiny $n{=}1$}}},
  enlarge x limits=0.07, tick label style={font=\scriptsize},
  ymajorgrids, grid style={draw=gray!30},
  legend style={at={(0.02,0.98)}, anchor=north west, font=\scriptsize,
    legend columns=4, draw=none}]
\addplot[draw=cOpsem, fill=cOpsem!60] table[col sep=comma, x=bin, y=opsem] {#1};
\addplot[draw=cHoare, fill=cHoare!60] table[col sep=comma, x=bin, y=hoare] {#1};
\addplot[draw=cWp, fill=cWp!60] table[col sep=comma, x=bin, y=wp] {#1};
\addplot[draw=cVcgen, fill=cVcgen!60] table[col sep=comma, x=bin, y=vcgen] {#1};
\legend{\textsc{opsem}, \textsc{hoare}, \textsc{wp}, \textsc{vcgen}}
\end{axis}
\end{tikzpicture}}

\begin{figure}[p]
\centering
\begin{subfigure}{\linewidth}
\centering
\familybars{data/svd-tokens-by-family.csv}{ymode=log, ymin=30, ymax=600,
  ytick={50,100,300}, yticklabels={50k,100k,300k}}{tokens per program}
\caption{Mean number of tokens per program (uncached input plus output), on a log scale.}
\label{fig:svdtokens-family}
\end{subfigure}
\medskip
\begin{subfigure}{\linewidth}
\centering
\familybars{data/svd-heartbeats-by-family.csv}{ymode=log, ymin=1000, ymax=200000,
  ytick={1000,10000,100000}, yticklabels={1k,10k,100k}}{heartbeats of the final proof}
\caption{Median heartbeats of the final proof, on a log scale.}
\label{fig:svdheartbeats-family}
\end{subfigure}
\medskip
\begin{subfigure}{\linewidth}
\centering
\familybars{data/svd-leanratio-by-family.csv}{ymin=0, ymax=1, ytick={0,0.25,0.5,0.75,1}}{Lean time / model time}
\caption{Ratio of the Lean time of all the checks to the time spent in the requests to the model, both summed over the programs of the category.}
\label{fig:svdleanratio-family}
\end{subfigure}
\caption{Cost on the SVD programs, by SV-COMP category: for each category and each method, over the programs that all four methods solve. $n$ is the number of programs in the category, 73 in all.}
\label{fig:cost-svd}
\end{figure}

\paragraph{Success on CLIB-106.}
Figure~\ref{fig:clibcdf} gives the
share of the 106 functions solved within $k$ checks, within $t$ seconds and within $T$
tokens. At the full budget of 50 calls, \textsc{wp} and \textsc{vcgen} solve 65.1\,\% of
the functions (69), \textsc{hoare} 64.2\,\% (68) and \textsc{opsem} 58.5\,\% (62):
the four methods end within seven points. \textsc{vcgen} is ahead for the first 30 calls
(48.1\,\% at 20 calls, against 34.0 to 41.5\,\%), then \textsc{hoare} and \textsc{wp}
catch up and \textsc{vcgen} flattens. In time and in tokens, the four methods stay within ten points of each other at every budget.

\begin{figure}[p]
\centering
\begin{subfigure}{\linewidth}
\centering
\begin{tikzpicture}
\begin{axis}[width=0.95\linewidth, height=0.38\linewidth,
  ymin=-3, ymax=100, ytick={0,25,50,75,100}, ymajorgrids, xmajorgrids,
  grid style={draw=gray!30}, tick label style={font=\scriptsize},
  ylabel={functions solved (\%)},
  every axis plot/.append style={thick, const plot},
  legend style={at={(0.97,0.03)}, anchor=south east, font=\scriptsize, draw=none,
    fill=white, fill opacity=0.8, text opacity=1},
  legend image post style={thick}, xmin=0, xmax=50, xtick={0,10,20,30,40,50},
  xlabel={checker calls $k$}]
\addplot[color=cOpsem] table[col sep=comma, x=x, y=opsem] {data/clib-checks-cdf.csv};
\addplot[color=cHoare] table[col sep=comma, x=x, y=hoare] {data/clib-checks-cdf.csv};
\addplot[color=cWp] table[col sep=comma, x=x, y=wp] {data/clib-checks-cdf.csv};
\addplot[color=cVcgen] table[col sep=comma, x=x, y=vcgen] {data/clib-checks-cdf.csv};
\legend{\textsc{opsem}, \textsc{hoare}, \textsc{wp}, \textsc{vcgen}}
\end{axis}
\end{tikzpicture}
\caption{within $k$ checker calls, rebuilt from the run, which allowed 100 calls.}
\label{fig:clibchecks}
\end{subfigure}
\medskip
\begin{subfigure}{\linewidth}
\centering
\begin{tikzpicture}
\begin{axis}[width=0.95\linewidth, height=0.38\linewidth,
  xmode=log, ymin=-3, ymax=100, ytick={0,25,50,75,100}, ymajorgrids, xmajorgrids,
  grid style={draw=gray!30}, tick label style={font=\scriptsize},
  ylabel={functions solved (\%)},
  every axis plot/.append style={thick, const plot},
  legend style={at={(0.97,0.03)}, anchor=south east, font=\scriptsize, draw=none,
    fill=white, fill opacity=0.8, text opacity=1},
  legend image post style={thick}, xmin=10, xmax=6000, xtick={10,100,1000}, xticklabels={10\,s,100\,s,1000\,s},
  xlabel={time $t$ of the attempt}]
\addplot[color=cOpsem] table[col sep=comma, x=x, y=opsem] {data/clib-time-cdf.csv};
\addplot[color=cHoare] table[col sep=comma, x=x, y=hoare] {data/clib-time-cdf.csv};
\addplot[color=cWp] table[col sep=comma, x=x, y=wp] {data/clib-time-cdf.csv};
\addplot[color=cVcgen] table[col sep=comma, x=x, y=vcgen] {data/clib-time-cdf.csv};
\legend{\textsc{opsem}, \textsc{hoare}, \textsc{wp}, \textsc{vcgen}}
\end{axis}
\end{tikzpicture}
\caption{within $t$ seconds of the whole attempt (logarithmic axis).}
\label{fig:clibtime}
\end{subfigure}
\medskip
\begin{subfigure}{\linewidth}
\centering
\begin{tikzpicture}
\begin{axis}[width=0.95\linewidth, height=0.38\linewidth,
  xmode=log, ymin=-3, ymax=100, ytick={0,25,50,75,100}, ymajorgrids, xmajorgrids,
  grid style={draw=gray!30}, tick label style={font=\scriptsize},
  ylabel={functions solved (\%)},
  every axis plot/.append style={thick, const plot},
  legend style={at={(0.97,0.03)}, anchor=south east, font=\scriptsize, draw=none,
    fill=white, fill opacity=0.8, text opacity=1},
  legend image post style={thick}, xmin=10000, xmax=3000000, xtick={10000,100000,1000000}, xticklabels={10k,100k,1M},
  xlabel={tokens $T$ spent by the attempt}]
\addplot[color=cOpsem] table[col sep=comma, x=x, y=opsem] {data/clib-tokens-cdf.csv};
\addplot[color=cHoare] table[col sep=comma, x=x, y=hoare] {data/clib-tokens-cdf.csv};
\addplot[color=cWp] table[col sep=comma, x=x, y=wp] {data/clib-tokens-cdf.csv};
\addplot[color=cVcgen] table[col sep=comma, x=x, y=vcgen] {data/clib-tokens-cdf.csv};
\legend{\textsc{opsem}, \textsc{hoare}, \textsc{wp}, \textsc{vcgen}}
\end{axis}
\end{tikzpicture}
\caption{within $T$ tokens, uncached input plus output (logarithmic axis).}
\label{fig:clibtokens}
\end{subfigure}
\caption{Share of the 106 CLIB functions solved, by method. An attempt that does not pass counts as a failure.}
\label{fig:clibcdf}
\end{figure}
\paragraph{Cost on CLIB-106.}
The costs are compared on the functions that the four methods all solve within 50 calls:
55 of the 106, that is 22 of A, 11 of B, 8 of C, 11 of D and 3 of E, so that E only gives
an indication (Figure~\ref{fig:cost-clib}). Over the 55
functions, \textsc{wp} and \textsc{opsem} spend 365k and 355k tokens on average,
\textsc{vcgen} 351k and \textsc{hoare} 337k: the methods are within 8\,\% of each other,
and none is the cheapest in more than two libraries (\textsc{hoare} in A and B,
\textsc{opsem} in C and E). The \textsc{vcgen} proofs
have the most heartbeats in each of the five libraries (13k to 62k, against 2k to 22k for
the other methods), and the highest ratio of the Lean time to the model time, from 0.28 to
0.54, against 0.04 to 0.35; over the 55 functions the ratio is 0.41 for \textsc{vcgen},
against 0.14 for \textsc{opsem}, 0.19 for \textsc{hoare} and 0.11 for \textsc{wp}.

\newcommand{\librarybars}[3]{%
\begin{tikzpicture}
\begin{axis}[ybar, width=0.95\linewidth, height=0.32\linewidth,
  bar width=6pt, #2, ylabel={#3},
  xtick={1,2,3,4,5},
  xticklabels={\shortstack{A\\{\tiny $n{=}22$}},
    \shortstack{B\\{\tiny $n{=}11$}},
    \shortstack{C\\{\tiny $n{=}8$}},
    \shortstack{D\\{\tiny $n{=}11$}},
    \shortstack{E\\{\tiny $n{=}3$}}},
  enlarge x limits=0.12, tick label style={font=\scriptsize},
  ymajorgrids, grid style={draw=gray!30},
  legend style={at={(0.02,0.98)}, anchor=north west, font=\scriptsize,
    legend columns=4, draw=none}]
\addplot[draw=cOpsem, fill=cOpsem!60] table[col sep=comma, x=bin, y=opsem] {#1};
\addplot[draw=cHoare, fill=cHoare!60] table[col sep=comma, x=bin, y=hoare] {#1};
\addplot[draw=cWp, fill=cWp!60] table[col sep=comma, x=bin, y=wp] {#1};
\addplot[draw=cVcgen, fill=cVcgen!60] table[col sep=comma, x=bin, y=vcgen] {#1};
\legend{\textsc{opsem}, \textsc{hoare}, \textsc{wp}, \textsc{vcgen}}
\end{axis}
\end{tikzpicture}}

\begin{figure}[p]
\centering
\begin{subfigure}{\linewidth}
\centering
\librarybars{data/clib-tokens-by-library.csv}{ymode=log, ymin=100, ymax=1000,
  ytick={100,200,400,800}, yticklabels={100k,200k,400k,800k}}{tokens per function}
\caption{Mean number of tokens per function (uncached input plus output), on a log scale.}
\label{fig:clibtokens-library}
\end{subfigure}
\medskip
\begin{subfigure}{\linewidth}
\centering
\librarybars{data/clib-heartbeats-by-library.csv}{ymode=log, ymin=1000, ymax=100000,
  ytick={10000,30000,100000}, yticklabels={10k,30k,100k}}{heartbeats of the final proof}
\caption{Median heartbeats of the final proof, on a log scale.}
\label{fig:clibheartbeats-library}
\end{subfigure}
\medskip
\begin{subfigure}{\linewidth}
\centering
\librarybars{data/clib-leanratio-by-library.csv}{ymin=0, ymax=0.6, ytick={0,0.2,0.4,0.6}}{Lean time / model time}
\caption{Ratio of the Lean time of all the checks to the time spent in the requests to the model, both summed over the functions of the library.}
\label{fig:clibleanratio-library}
\end{subfigure}
\caption{Cost on CLIB-106, by library: for each library and each method, over the functions that all four methods solve within 50 calls. $n$ is the number of functions in the library, 55 in all.}
\label{fig:cost-clib}
\end{figure}

\subsection{Interpretation}

The three benchmarks tell nearly the same story.
\emph{The method changes the speed more than the final success.} The methods end within
7, 12 and 7 points on Textbook, SVD and CLIB, but \textsc{vcgen} is ahead at small
budgets on Textbook (80.7\,\% at 5 calls, against 57.8 to 62.7\,\%) and on CLIB (48.1\,\%
at 20 calls, against 34.0 to 41.5\,\%), and level with the best on SVD (76.0\,\% at 11
calls, as \textsc{hoare}), while \textsc{opsem} is the slowest on Textbook and SVD.
\textsc{opsem} ends last on the three benchmarks,
while \textsc{hoare}, \textsc{wp} and \textsc{vcgen} are within five points of each
other.
\emph{Reasoning directly on the semantics costs tokens.} The agent rebuilds by hand what
a logic or a generator does for it: \textsc{opsem} is the dearest in every size bin of
Textbook and in every large category of SVD, while on CLIB the four methods are within
8\,\% of each other.
\emph{The generator moves the work from the agent to Lean.} \textsc{vcgen} is the
cheapest for the agent on Textbook and SVD and the fastest at small budgets on Textbook and CLIB,
but its final proofs are the heaviest for Lean on every benchmark, and Lean then spends a
third or more of the time of the model (a ratio of 0.33 on the largest Textbook programs
and 0.41 on CLIB, against 0.09 to 0.19 for the other methods).

\section{An Excursion into Concurrency}\label{sec:excursion}

We next extend the \LHL{} framework and its mechanisation in Lean to concurrent
programs. We consider shared-memory concurrency under \emph{sequential consistency}
(SC)~\citep{lamport1979sc}, the simplest and most intuitive model of concurrency: the
instructions of different threads may be interleaved arbitrarily, while the
instructions of each thread are always executed in order. That is, every execution of
a concurrent program is an interleaving of the executions of its threads, and a write
by one thread is visible to all other threads as soon as it is executed. In what
follows, we mirror the structure of Sections~\ref{sec:lhl} to~\ref{sec:methods}: we
present the language, its semantics and its specifications
(\S\ref{sec:conc-lang}); we then describe their mechanisation in Lean and the two proof
methods we have developed for them (\S\ref{sec:conc-methods}); and we finally verify
several examples with both methods (\S\ref{sec:conc-examples}).

\subsection{Syntax, Semantics and Specifications}\label{sec:conc-lang}

\begin{figure}[!tbp]
\centering
\small
\[
\begin{array}{@{}l@{\ }c@{\ }l@{}}
C & ::= & \mathit{bc} \mid C \mathbin{;} C \mid \kw{if}\ b\ \kw{then}\ C\ \kw{else}\ C
  \mid \kw{while}\ b\ \kw{do}\ C \mid C \parallel C
  \mid \langle c \rangle \mid \langle \kw{await}\ b\ \kw{then}\ c \rangle \\
\mathit{cprog} & ::= & \kw{globals}\ \bar g\ \ \kw{arrays}\ a_1[e_1], \dots, a_m[e_m]\ \ \mathit{proc}\ \dots\ \mathit{proc}\ \
  \kw{locals}\ \bar y\ \ \kw{main}\ C \\
\mathit{cspec} & ::= & (\mathit{pre} : \mathit{State} \to \mathrm{Prop},\ \
  \mathit{post} : \mathit{State} \to \mathit{State} \to \mathrm{Prop}) \\[1ex]
r & ::= & \cf{C} \mid \mathsf{seq}\ r\ C \mid \mathsf{ret}\ \mathit{mv}
  \mid \mathsf{frame}\ \mathit{dst}\ \lambda\ r
  \mid \mathsf{par}\ \lambda_1\ r_1\ \lambda_2\ r_2 \\
\mathit{res} & ::= & \config{r}{\sigma} \mid \mathsf{fault}\ k
\end{array}
\]
\caption{Syntax of concurrent programs, specifications and runtime terms.}
\label{fig:csyntax}
\end{figure}

\paragraph{Syntax.}
Figure~\ref{fig:csyntax} gives the syntax of concurrent programs, which extends that of
Figure~\ref{fig:syntax}. A concurrent command $C$ is built from the basic commands
$\mathit{bc}$ of Figure~\ref{fig:syntax} with the same constructs as sequential commands
($\mathbin{;}$, $\kw{if}$ and $\kw{while}$), together with three concurrent constructs:
the \emph{parallel composition} $C_1 \parallel C_2$, which runs $C_1$ and $C_2$ as two
threads; the \emph{atomic block} $\langle c \rangle$, which runs the sequential command
$c$ in a single step; and $\langle \kw{await}\ b\ \kw{then}\ c \rangle$, which waits until
$b$ holds and then runs $c$ atomically, in the same step as the test. As such, every
sequential command is also a concurrent command, which runs statement by statement,
interleaved with the other threads; conversely, a loop or a branch of a concurrent
command may contain an $\kw{await}$ or a parallel composition, which a sequential command
cannot. Locks are not primitive, but they can be implemented with $\kw{await}$: a lock
held in a global $l$ is acquired by $\langle \kw{await}\ l = 0\ \kw{then}\ l := 1\rangle$
and released by $l := 0$.

A concurrent program ($\mathit{cprog}$) differs from a sequential one
($\mathit{prog}$ in Figure~\ref{fig:syntax}) in where it starts. In a sequential program,
$\kw{main}$ names a procedure; in a concurrent program, $\kw{main}\ C$ gives the command
$C$ to run, and $\kw{locals}\ \bar y$ declares the local variables that $C$ uses. They
start at $0$, and every thread forked by $\parallel$ starts with a copy of them. The
procedures $\mathit{proc}$, on the other hand, are exactly those of
Figure~\ref{fig:syntax}, and they are sequential: a procedure body is a sequential
command, so a procedure contains no $\parallel$ and no $\kw{await}$, but it may call other
procedures, or itself recursively. Two threads may run the same procedure at the same
time, each in its own frames. As in the sequential setting, the global scalars and arrays
form the \emph{shared} state $\gamma$, whereas the locals $\lambda$ are private to a thread:
threads communicate only through the global state. We write $\prog$ for a concurrent
program, $\prog.\mathit{main}$ for its command after $\kw{main}$, and $\prog.\mathit{table}$
for its procedure table, which maps a procedure name $p$ to the procedure $\prog(p)$, as
in Figure~\ref{fig:lhl}.

Figure~\ref{fig:pqs} gives an example: a recursive quicksort with Lomuto's
partition~\citep{clrs}, parallelised at the top level. The command $\kw{main}$ partitions
the whole array around a pivot, and then sorts the two sides in parallel; each thread
calls the sequential, recursive procedure \texttt{quicksort} on its side. The two threads
share the array $a$, but each works on a disjoint segment of it, and both run
\texttt{partition} and \texttt{quicksort} at the same time.

\begin{figure}[!tbp]
\centering
\begin{lstlisting}[style=lhl]
globals n    arrays a[n]
partition(lo, hi) locals piv, i, j, v, t {
  piv := a[hi]; i := lo-1; j := lo;
  while j < hi do {
    v := a[j];
    if v <= piv then { i := i+1; t := a[i]; a[i] := v; a[j] := t } else skip;
    j := j+1
  };
  t := a[i+1]; a[i+1] := piv; a[hi] := t;
  return i+1
}
quicksort(lo, hi) locals p {
  if lo < hi then {
    p := call partition(lo, hi); call quicksort(lo, p-1); call quicksort(p+1, hi)
  } else skip
}
locals p
main
  if 0 < n-1 then {
    p := call partition(0, n-1);
    call quicksort(0, p-1)  ||  call quicksort(p+1, n-1)
  } else skip
\end{lstlisting}
\smallskip

\small
\begin{tabular}{@{}r@{\ }c@{\ }l@{}}
$\mathit{pre}(\langle(\rho,\alpha),\lambda\rangle)$ & $=$ &
  $0 \le \rho(n) \wedge |\alpha(a)| = \rho(n)$ \\
$\mathit{post}(\langle(\rho_0,\alpha_0),\lambda_0\rangle,\ \langle(\rho,\alpha),\lambda\rangle)$ & $=$ &
  $\mathsf{sorted}(\alpha(a)) \wedge \mathsf{perm}(\alpha(a),\ \alpha_0(a))$ \\
\end{tabular}
\caption{The program parallelQuickSort, in the syntax of Figure~\ref{fig:csyntax}, and its
specification. The two calls to \texttt{quicksort} in $\kw{main}$ run in parallel, each on
one side of the pivot.}
\label{fig:pqs}
\end{figure}

\paragraph{Semantics.}
Recall that the semantics of sequential programs is big-step (Figure~\ref{fig:lhl}): it
relates a command and an initial state directly to the final outcomes of its executions.
This is no longer adequate for concurrency. The behaviour of a thread depends on the steps
that the other threads take while it runs, and a big-step relation, which hides the
intermediate states, cannot express how these steps interleave. We therefore give
concurrent programs a \emph{small-step} semantics, with the judgment
\[
\cres{r}{\sigma}{\mathit{res}} \qquad \text{where } \mathit{res} ::= \config{r'}{\sigma'} \mid \mathsf{fault}\ k
\]
That is, in the procedure table $F$, the runtime term $r$ in the state $\sigma$ either takes
a step to $r'$ in the state $\sigma'$, or faults with the fault $k$, which ends the whole
program. A runtime term (Figure~\ref{fig:csyntax}) describes a running thread: $\cf{C}$
is the code $C$, not yet run; $\mathsf{seq}\ r\ C$ runs $r$ and then $C$;
$\mathsf{ret}\ \mathit{mv}$ is a thread that has returned the value $\mathit{mv}$;
$\mathsf{frame}\ \mathit{dst}\ \lambda\ r$ is a call in progress, which records the
caller's locals $\lambda$ as the call rule of Figure~\ref{fig:lhl} does; and
$\mathsf{par}\ \lambda_1\ r_1\ \lambda_2\ r_2$ is a pair of threads with their own locals.
The state $\sigma = \langle \gamma, \lambda \rangle$ is the \emph{view} of the thread: the
shared state $\gamma$ and its own locals $\lambda$.

The rules are those one would expect. A basic command takes one step, with the evaluation
and the faults of the sequential semantics; its expressions are evaluated within that
step. A compound command takes one step to test its guard or to unfold a sequence, and a
call enters a frame. A parallel composition forks into a $\mathsf{par}$ node, whose two
branches take steps on their own views, in any order: this is where the interleaving
arises. The node joins when both branches have finished. An atomic block, and the body of
an $\kw{await}$ whose guard holds, run to their end in a single step, by the big-step
relation of Figure~\ref{fig:lhl}: the sequential semantics is thus reused as it is. A
thread with no applicable step \emph{waits}, and may take one after another thread has
changed the shared state; in particular, $\kw{assume}\ b$ behaves as
$\langle \kw{await}\ b\ \kw{then}\ \kw{skip} \rangle$. Finally,
$\mathsf{Reach}_F(r, \sigma, o)$ collects the outcomes of the complete executions of $r$:
either a final state, once every thread has finished, or a fault. An execution that
diverges or deadlocks has no outcome.

\paragraph{Specifications.}
A concurrent specification $\mathit{cspec} = (\mathit{pre}, \mathit{post})$
(Figure~\ref{fig:csyntax}) consists of a precondition on the initial state and a
postcondition relating the initial state to the final state. This differs slightly from
the sequential setting, where the postcondition relates the initial state to an
\emph{exit} of \texttt{main}, that is, to its final state together with the value it
returned, if any. In a concurrent program, \texttt{main} is a command rather than a
procedure, and it returns no value; its postcondition is thus a relation on states. A
program $\prog$ meets $\mathit{cspec}$, written $\mathsf{CHolds}(\mathit{cspec}, \prog)$,
when, from every initial state in $\mathsf{InitState}(\prog)$
(defined as in Figure~\ref{fig:run}) that satisfies the precondition, no interleaving of
\texttt{main} faults, and every interleaving that terminates ends in a state that the
postcondition relates to the initial state. That is, $\mathsf{CHolds}$ is the concurrent
counterpart of $\mathsf{Holds}$: safe partial correctness, over \emph{all} interleavings.
As before, an execution that diverges, or one that blocks (now including one that
deadlocks), owes nothing. Note that the specification speaks only of \texttt{main}:
procedures are run through the procedure table $\prog.\mathit{table}$, but they have no
specifications of their own at this level. Procedure contracts reappear in the
rely-guarantee method of \S\ref{sec:conc-methods}, as contract tables. Finally, on
sequential code the two settings agree: for a sequential command $c$, the thread $\cf{c}$
reaches exactly the outcomes of $c$ in the big-step semantics, so it is safe in the
concurrent sense exactly when $c$ is safe in the sense of Figure~\ref{fig:run}.

\subsection{LHL Concurrency in Lean and Proof Methods}\label{sec:conc-methods}

We mechanise the concurrent language analogously, in the Lean library \texttt{LHLConc}
(the \texttt{concurrency/} directory of the release). It imports the sequential core of
Section~\ref{sec:lean} and does not change it. As in the sequential setting, the syntax and
the semantics are the trusted definitions (\lean{LHLConc/Syntax.lean} and
\lean{LHLConc/Semantics.lean}): the step relation is an inductive relation \lean{CStep},
and the specification is
\begin{lstlisting}[style=lean]
def CHolds (s : CSpec) (P : CProgram) : Prop :=
  ∀ σ₀, P.IsEntryState σ₀ → s.pre σ₀ → CSafe P.table (.src P.main) σ₀ (s.post σ₀)
\end{lstlisting}
The adequacy theorem of \lean{LHLConc/Adequacy.lean} relates the small-step semantics of
sequential code to the big-step semantics of Figure~\ref{fig:lhl}, as described above. We
have developed two proof methods for concurrent programs: \hsc{conc-opsem}, which reasons
directly on the concurrent semantics, and \hsc{conc-rg}, which is based on rely-guarantee
reasoning~\citep{jones1983rg}. Their tasks follow the pattern of
\S\ref{sec:methods}, with one difference: a concurrent task states only the positive
theorem.

\paragraph{\hsc{conc-opsem}: reasoning directly on the concurrent semantics.}
This method is the concurrent counterpart of \hsc{opsem}. The goal is
\lean{CHolds spec program} itself: from every initial state that satisfies the
precondition, no interleaving faults and every terminating one ends in a state that
satisfies the postcondition. The agent gets the definitions of the concurrent language and
of its semantics, their notation, the sequential core (whose big-step relation runs the
atomic blocks), the interpreter, and the data lemmas of \hsc{opsem}, and no lemma about the
concurrent semantics: no closure of the step relation under sequences of steps, no
inversion lemmas, and no invariant principle. As with \hsc{opsem}, this is a freestyle
method: the agent is free to invent a proof method, and to prove it sound before using
it. A natural one is an invariant over configurations that every step of every thread
preserves.

\paragraph{\hsc{conc-rg}: rely-guarantee reasoning.}
Rely-guarantee reasoning~\citep{jones1983rg,xu1997rg} verifies each thread in isolation,
against an abstraction of the other threads. The \emph{rely} $\mathcal{R}$ describes the
steps that the environment of a thread may take, and the \emph{guarantee} $\mathcal{G}$ the
steps that the thread itself may take; both are relations on the shared state, before and
after a step. A
rely-guarantee triple has the form
\[
\rg{P}{C}{Q}{\mathit{Ret}}
\]
Intuitively, it states that, from any state satisfying the precondition $P$, and alongside
any environment whose steps satisfy $\mathcal{R}$, the command $C$ never faults, every step
it takes satisfies $\mathcal{G}$, and it ends in a state satisfying $Q$ if it falls off its
end, or $\mathit{Ret}\ \mathit{mv}$ if it returns the value $\mathit{mv}$. Assertions and
relations may also mention a \emph{ghost} state, auxiliary state of the proof in the style
of Owicki and Gries~\citep{owicki1976}, which the program never reads. The contract table
$\Gamma$ gives procedures their specifications, so that procedure bodies may call each
other, recursively. The key rule is that of parallel composition: each thread relies on
the steps that the other thread guarantees, and the parent guarantees what either thread
does. Unlike in the classical presentations, the triple is not an inductive judgment: it is
\emph{defined} on the small-step semantics, and each rule is a theorem proved once against
that definition.
The premise of the rule for atomic blocks is the sequential safety of the block's body,
which can be discharged with the \hsc{wp} calculus of Section~\ref{sec:wp}: the sequential
and the concurrent methods thus compose. The goal of a \hsc{conc-rg} task is that a
derivation exists, for some ghost type, contract table, rely, guarantee and precondition;
its soundness theorem gives the trusted statement:
\begin{lstlisting}[style=lean]
theorem programProvable_cholds : ProgramProvable s P → CHolds s P
\end{lstlisting}

\subsection{Examples and Evaluation}\label{sec:conc-examples}

We have verified a number of concurrent programs with both methods.
Here we present three of them: the parallel quicksort of Figure~\ref{fig:pqs}, and two
variants of the on-the-fly garbage collector of Dijkstra et
al.~\citep{dijkstra1978onthefly}, a coarse-grained and a fine-grained one. We verify each
of them with both \hsc{conc-opsem} and \hsc{conc-rg}.

\paragraph{Parallel Quick Sort: \hsc{conc-opsem} Reasoning.}
For the program of Figure~\ref{fig:pqs}, the \hsc{conc-opsem} goal is
\begin{lstlisting}[style=lean]
theorem parallelQuickSort_ok : CHolds spec program
\end{lstlisting}
That is, from every initial state in which $n \ge 0$ and the array $a$ has $n$ cells, with
arbitrary contents, no interleaving faults, and in particular no access is out of bounds;
and every interleaving that terminates leaves $a$ sorted and a permutation of its initial
contents. The difficulty lies in the interleaving of the two threads: each must be shown
never to write to the other's segment, across every interleaving of their recursive calls,
and the pivot that separates the two segments must stay in place.

\paragraph{Parallel Quick Sort: \hsc{conc-rg} Reasoning.}
The \hsc{conc-rg} goal for the same program is
\begin{lstlisting}[style=lean]
theorem parallelQuickSort_ok : ProgramProvable spec program
\end{lstlisting}
Our derivation gives each procedure a family of contracts, indexed by the segment
$[L, H]$ on which it works and by a logical variable $A$, the contents of the array before
the call. Each contract relies on the environment leaving the cells of $[L, H]$
unchanged, and guarantees that the procedure writes only within $[L, H]$. The contract of
\texttt{quicksort} states that, at the end, the cells of the segment are sorted and form a
permutation of their initial contents in $A$, and that the procedure changed nothing outside
the segment; it is used recursively, through
the contract table. The two threads of $\kw{main}$ work on the segments on either side of
the pivot, so that the guarantee of each is included in the rely of the other, and their
postconditions combine at the join into a sorted permutation of the whole array. Interestingly,
the derivation needs no ghost state: the logical variable $A$ plays its role.

\paragraph{Coarse-grained Dijkstra's Concurrent GC: \hsc{conc-opsem} Reasoning.}
In the on-the-fly collector of Dijkstra et al.~\citep{dijkstra1978onthefly}, a
\emph{mutator} changes a graph of nodes while a \emph{collector}, running alongside it with
no synchronisation beyond a few atomic steps, marks the nodes reachable from the roots and
appends the others to a free list. Every node has two outgoing edges and a colour (white,
grey or black). The collector shades the roots, then repeatedly scans the nodes, shading the
successors of every grey node and blackening it, until a scan finds no grey node; it then
appends every white node to the free list and whitens the black ones. The mutator's only
operation is to redirect an outgoing edge of a reachable node towards a reachable node, and
to shade the target of the edge it last redirected. Figure~\ref{fig:gc} gives our model of
the coarse-grained solution (Section~5 of the original paper), in which these two mutator
steps form a single atomic block. The graph consists of $M$ nodes, the first $R$ of which
are the roots, stored in the shared arrays $\mathit{left}$, $\mathit{right}$ and
$\mathit{col}$. The mutator chooses its edge and its target with $\kw{havoc}$, so that the
proof covers every mutator that the original paper allows. Reachability, which no
expression of the language states, is computed by the program itself, inside the atomic
blocks that need it.

The specification is safety: the precondition requires $2 \le R \le M$, every edge to point
to a node and no node to be black, and the postcondition is $\mathrm{True}$. As such, the
\hsc{conc-opsem} goal
\begin{lstlisting}[style=lean]
theorem gcCoarse_ok : CHolds spec gcCoarse
\end{lstlisting}
states that no interleaving faults. The faults are those of the assertions in the
collector, which fail if it appends a reachable node to the free list (the correctness
condition CC2 of the original paper) or meets a grey node while appending, together with
every out-of-bounds access.

\begin{figure}[!tbp]
\centering
\begin{lstlisting}[style=lhl]
globals M, R   arrays left[M], right[M], col[M], mreach[M], creach[M]
locals n, s, t, pn, ps, u, rj, rr, i, k, c
main  mutator || collector

mutator:
  pn := NIL; ps := 0;
  while true do {
    havoc n; havoc s; havoc t;
    ⟨ if ps = 0 then u := left[pn] else u := right[pn];  shade(u);
      reach(mreach);
      if ok(n, t) then { if s = 0 then left[n] := t else right[n] := t; pn := n; ps := s }
      else skip ⟩
  }

collector:
  while true do {
    i := 0; while i < R do { ⟨ shade(i) ⟩; i := i+1 };
    i := 0; k := M;
    while 0 < k do {
      c := col[i];
      if c = grey then { k := M; ⟨ shade(left[i]); shade(right[i]); col[i] := black ⟩ }
      else k := k-1;
      i := (i+1) % M
    };
    i := 0;
    while i < M do {
      c := col[i];
      if c = white then ⟨ reach(creach); if creach[i] = 1 then assert false else append(i) ⟩
      else if c = black then col[i] := white else assert false;
      i := i+1
    }
  }
\end{lstlisting}
\caption{The coarse-grained on-the-fly collector (gcCoarse); \texttt{mutator} and
\texttt{collector} name the two threads' commands. The macros expand to sequential
code: $\mathsf{shade}(e)$ makes the node $e$ grey if it is white; $\mathsf{reach}(a)$ marks
in the array $a$ the nodes reachable from the roots; $\mathsf{ok}(n, t)$ checks that $n$ and
$t$ are nodes marked reachable in $\mathit{mreach}$; and $\mathsf{append}(i)$ puts the node
$i$ at the head of the free list, which hangs off the root $\mathit{FREE} = 1$. The root
$\mathit{NIL} = 0$ stands for a missing edge, and $\mathit{white}$, $\mathit{grey}$ and
$\mathit{black}$ are $0$, $1$ and $2$.}
\label{fig:gc}
\end{figure}

\paragraph{Coarse-grained Dijkstra's Concurrent GC: \hsc{conc-rg} Reasoning.}
The \hsc{conc-rg} goal is
\begin{lstlisting}[style=lean]
theorem gcCoarse_ok : ProgramProvable spec gcCoarse
\end{lstlisting}
Our derivation uses a single piece of ghost state: the edge that the mutator last
redirected, which the original paper's invariant speaks of and which the collector's
assertions read from the ghost rather than from the mutator's locals. Both threads preserve
a shared invariant: the memory is well formed, and the source of the last redirected edge is
reachable. The mutator guarantees that each of its steps has the shape of its atomic block
(shade the target of the last edge, then possibly redirect an edge of a reachable node
towards a reachable node, which becomes the last edge); the collector guarantees that it
leaves the ghost unchanged and never makes a reachable node unreachable. Each guarantee is
the other thread's rely. The collector's phases are then annotated with the original
paper's predicates on the graph, each stable under the mutator's guarantee. The program
has no procedures, so the contract table is empty, and the closed system takes the empty
rely.

\paragraph{Fine-grained Dijkstra's Concurrent GC: \hsc{conc-opsem} Reasoning.}
In the fine-grained solution (Section~6 of the original paper), the mutator's atomic block
is split into two, and the collector's treatment of a grey node into five steps, of which
only the two shadings are atomic:
\begin{lstlisting}[style=lhl]
mutator:  ...
          while true do {
            ⟨ if ps = 0 then u := left[pn] else u := right[pn];  shade(u) ⟩;
            havoc n; havoc s; havoc t;
            ⟨ reach(mreach); if ok(n, t) then ... else skip ⟩ }
collector: ...
           if c = grey then {
            k := M; m1 := left[i]; ⟨ shade(m1) ⟩; m2 := right[i]; ⟨ shade(m2) ⟩;
            col[i] := black } ...
\end{lstlisting}
The specification is the same, and so is the \hsc{conc-opsem} goal,
\begin{lstlisting}[style=lean]
theorem gcFine_ok : CHolds spec gcFine
\end{lstlisting}
The difficulty is that the correctness argument must now cover every interleaving of these
finer steps: the original paper reduces the collector's finer steps to two atomic shadings,
whereas a proof on the semantics must state, at each intermediate point, what holds there.

\paragraph{Fine-grained Dijkstra's Concurrent GC: \hsc{conc-rg} Reasoning.}
The \hsc{conc-rg} goal is
\begin{lstlisting}[style=lean]
theorem gcFine_ok : ProgramProvable spec gcFine
\end{lstlisting}
The derivation follows that of the coarse-grained solution, with one refinement of the
ghost state: besides the last redirected edge, it records whether that edge is
\emph{pending}, that is, redirected but its target not yet shaded. The mutator's guarantee
then has three cases: the first atomic block (shade the target of a pending edge, which is
then no longer pending), the second (redirect an edge, which becomes the last one and is
pending), and a second block that does nothing. The collector's guarantee is unchanged, and
the collector's assertions inside its five steps hold whatever the ghost's flag, so that the
mutator's guarantee need not know where the collector is.

\begin{figure}[!tbp]
\centering
\begin{tikzpicture}
\begin{groupplot}[group style={group size=2 by 1, horizontal sep=1.6cm},
  width=0.42\linewidth, height=0.33\linewidth,
  xtick={1,2,3}, xticklabels={parallelQS, gcCoarse, gcFine}, enlarge x limits=0.3,
  tick label style={font=\scriptsize}, label style={font=\scriptsize},
  title style={font=\scriptsize}, ymajorgrids, grid style={draw=gray!30}, ymin=0]
\nextgroupplot[ybar, bar width=8pt, title={model steps}, ymax=320,
  legend style={at={(0.5,0.97)}, anchor=north, font=\scriptsize, draw=none, legend columns=2}]
\addplot[draw=cOpsem, fill=cOpsem!60] table[col sep=comma, x=x, y=opsem_steps] {data/conc-effort.csv};
\addplot[draw=cRG, fill=cRG!60] table[col sep=comma, x=x, y=rg_steps] {data/conc-effort.csv};
\legend{\hsc{conc-opsem}, \hsc{conc-rg}}
\nextgroupplot[ybar, bar width=8pt, title={tokens (millions)}, ymax=3.4]
\addplot[draw=cOpsem, fill=cOpsem!60] table[col sep=comma, x=x, y=opsem_mtokens] {data/conc-effort.csv};
\addplot[draw=cRG, fill=cRG!60] table[col sep=comma, x=x, y=rg_mtokens] {data/conc-effort.csv};
\end{groupplot}
\end{tikzpicture}
\caption{The agent's model steps and tokens on the three concurrent programs, where parallelQS denotes the parallelQuickSort program, with
\hsc{conc-opsem} and \hsc{conc-rg} (Table~\ref{tab:conc-results}).}
\label{fig:conc-results}
\end{figure}
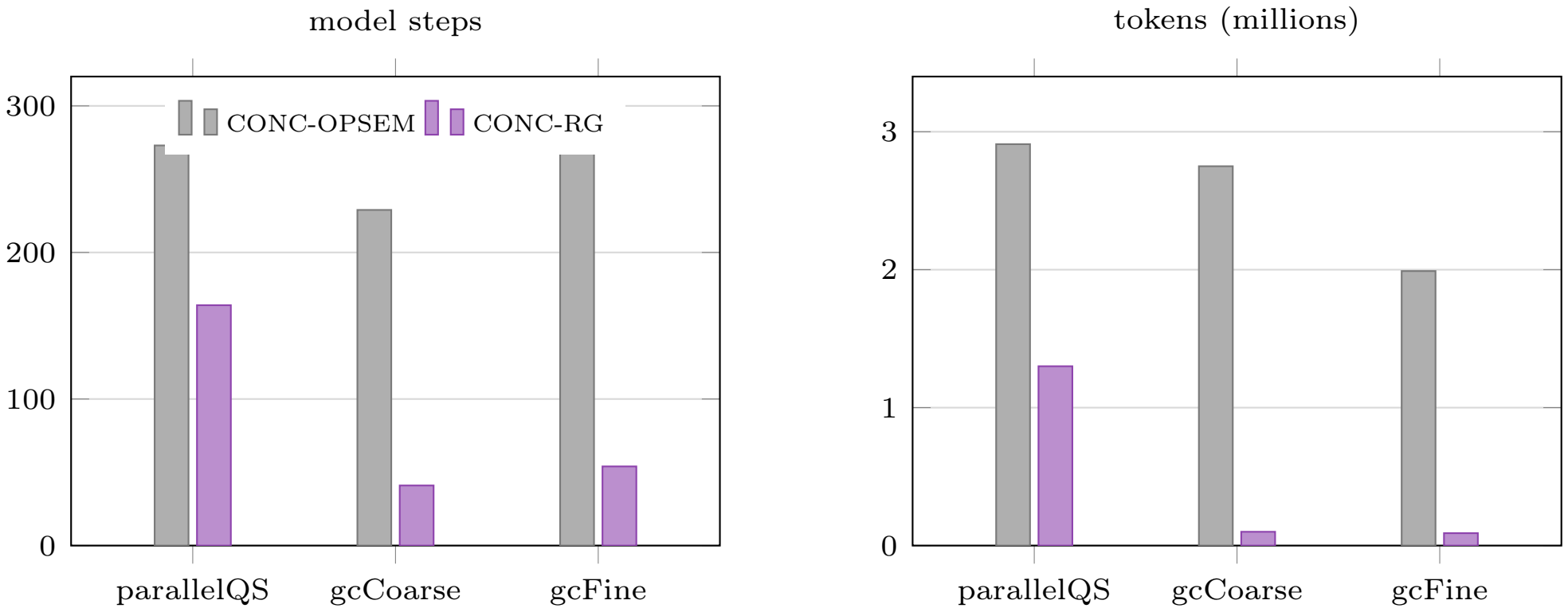

\paragraph{Results.}
Table~\ref{tab:conc-results} and Figure~\ref{fig:conc-results} report, for each program and
method, the number of model steps (the agent's turns) and the tokens that the agent
spent, counted as in Section~\ref{sec:eval} (uncached input plus output). These runs
differ from the experiments of Section~\ref{sec:eval}: the harness is Muse Code, which compacts
its context, with a high reasoning effort, four hours per proof and no budget of checker
calls, so that the agent's calls to Lean are not counted. The grader accepts all six
proofs.
\hsc{conc-rg} is cheaper on all three programs, and markedly so on the collectors. On
gcCoarse, it needs 41 model steps instead of 229, and 0.10M tokens instead of 2.75M: that
is, 5.6 times fewer steps and 27 times fewer tokens. On gcFine, it needs 54 steps
instead of 269 (5.0 times fewer) and 0.09M tokens instead of 1.99M (22 times fewer). On
parallelQuickSort, the gap is narrower: 164 steps instead of 273 (1.7 times fewer), and
1.30M tokens instead of 2.91M (2.2 times fewer). The figures of gcCoarse with
\hsc{conc-rg} are those of the attempt that succeeded; an earlier attempt, cut short by a
failure of our infrastructure after 275 model responses, is not included, and counting
it the cell would cost 2.2M tokens. We believe that this reflects the
structure of the programs. The two threads of a collector interfere constantly: with
\hsc{conc-opsem}, the agent must first devise a way of reasoning about all their
interleavings, whereas \hsc{conc-rg} provides one, and lets it verify each thread in
isolation against the other's guarantee. In parallelQuickSort, by contrast, the two threads
work on disjoint segments and barely interfere, and much of the effort lies in the
sequential, recursive reasoning about \texttt{partition} and \texttt{quicksort}, which both
methods must carry out.

\begin{table}[!tbp]
\centering
\small
\begin{tabular}{@{}lrrrrrr@{}}
\toprule
 & \multicolumn{2}{c}{parallelQuickSort} & \multicolumn{2}{c}{gcCoarse} & \multicolumn{2}{c}{gcFine} \\
\cmidrule(lr){2-3}\cmidrule(lr){4-5}\cmidrule(l){6-7}
 & \hsc{conc-opsem} & \hsc{conc-rg} & \hsc{conc-opsem} & \hsc{conc-rg} & \hsc{conc-opsem} & \hsc{conc-rg} \\
\midrule
model steps & 273 & 164 & 229 & 41 & 269 & 54 \\
tokens & 2.91M & 1.30M & 2.75M & 0.10M & 1.99M & 0.09M \\
\bottomrule
\end{tabular}
\caption{The agent's model steps and tokens (uncached input plus output) on the three
concurrent programs, with \hsc{conc-opsem} and \hsc{conc-rg}, in the Muse Code harness.}
\label{tab:conc-results}
\end{table}

\section{Conclusion and future work}

We asked which deductive proof method makes an agent's work easiest when it proves
programs in Lean, where the kernel checks everything against the operational
semantics of the language. We ran the same agent on the same programs under four
methods (\textsc{opsem}, \textsc{hoare}, \textsc{wp} and \textsc{vcgen}), on three
benchmark families. The methods end with close success rates, within twelve points on
each family, and in the same order: \textsc{opsem}, where the agent reasons directly on
the semantics, is last on all three, while \textsc{hoare}, \textsc{wp} and \textsc{vcgen}
are within five points of each other. They do not get there at the same pace:
\textsc{vcgen} is ahead at small budgets on Textbook and CLIB and \textsc{opsem} is the
slowest on Textbook and SVD, where it is also the dearest in tokens and \textsc{vcgen}
the cheapest; but the final proofs of \textsc{vcgen} are the heaviest for
Lean on every benchmark. On CLIB the token costs of the four methods are within
8\,\%, with \textsc{hoare} the cheapest.

One way to explain the advantage of \textsc{vcgen} is that part of the reasoning is
done symbolically, up front, by the generator,  no longer by the agent.
Techniques from the program verification literature could thus help LLM code proofs
to scale. However, a  surprise to us was how well pure semantic reasoning fares.
We have observed LLMs reproving Hoare logic rules as lemmas on their own, in the
course of individual program proofs. Researchers should be open to the possibility
that LLMs can design, or co-design with humans, symbolic proof techniques more
efficient or more widely applicable than those of the literature: the
\textsc{vcgen} method of this study was obtained from a less efficient prior version
by optimizations that we carried out together with an LLM.
The results on \textsc{vcgen} characterise our implementation of the generator, a
prototype whose proofs are heavy for Lean; a more efficient generator could change them.

Semantic proofs also apply immediately, when symbolic techniques are not to hand.
Verification-condition generation is very well developed for sequential programs
without dynamic allocation or concurrency, and less so outside of that niche; our
results say nothing yet about proofs with a heap. We therefore begin a verifier
with purely semantic proofs, and then the human and the LLM improve it together.
The results hold for programs once translated into our language: the fidelity of
the translation is not part of what the kernel checks.

In this initial study we did not consider more advanced verification theories such
as temporal or separation logic, and took a minimalist rather than a maximalist
approach, to advance understanding. We invite the community to help explore the
space, and to map out the potential of code proof and LLMs working together.

\bibliographystyle{plainnat}
\bibliography{references}

\appendix

\end{document}